\pdfoutput=1
\documentclass[aps,prapplied,reprint,twocolumn,superscriptaddress,amsmath,amssymb,floatfix]{revtex4-2}
\usepackage[utf8]{inputenc}
\usepackage[T1]{fontenc}
\usepackage{graphicx}
\usepackage{textcomp}
\usepackage[colorlinks=true,allcolors=blue]{hyperref}

\newcommand{\afftohoku}{Mechanical Systems Engineering, Graduate School of Engineering, Tohoku University, Aoba 6-6-01 Aramaki, Aoba-ku, Sendai, 980-8579, Japan}
\newcommand{\afflyon}{Univ Lyon, CNRS, INSA-Lyon, Universit\'e Claude Bernard Lyon 1, CETHIL UMR5008, F-69621, Villeurbanne, France}

\begin{document}
\raggedbottom

\title{Direct current generation from near-field thermal radiation via photon-assisted tunneling}

\author{Yuji Oka}
\affiliation{\afftohoku}
\author{Zhen Liu}
\email[Contact author: ]{liu.zhen.a3@tohoku.ac.jp}
\affiliation{\afftohoku}
\author{Yusei Takai}
\affiliation{\afftohoku}
\author{Olivier Merchiers}
\affiliation{\afflyon}
\author{Hiroo Yugami}
\affiliation{\afftohoku}
\author{P.-Olivier Chapuis}
\email[Contact author: ]{pierre-olivier.chapuis@insa-lyon.fr}
\affiliation{\afflyon}
\author{Makoto Shimizu}
\email[Contact author: ]{makoto.shimizu.a3@tohoku.ac.jp}
\affiliation{\afftohoku}

\begin{abstract}
This study theoretically investigates direct current generation from near-field thermal radiation (NFTR) via photon-assisted tunneling (PAT) in a planar metal--insulator--metal (MIM) tunnel diode. In this mechanism, the electromagnetic field associated with thermal radiation absorbed within the tunnel barrier induces an AC voltage across the junction, which is subsequently rectified by the structural asymmetry of the barrier. By combining fluctuational electrodynamics with a PAT current model, we demonstrate that the short-circuit current density increases significantly as the vacuum gap between the emitter and the diode decreases to the nanoscale, enabling current generation from moderate-temperature heat sources. The analysis further demonstrates that the generated current is not determined by the absorbed heat flux but by the root mean square of the voltage induced across the tunnel barrier (field autocorrelation) and the rectification characteristics of the barrier profile. In particular, PAT current enhancement is favored by a tunnel-layer dielectric response with low loss, a small real part of the dielectric function, and spectral overlap between near fields and the low-loss response region of the tunnel-layer permittivity. The results clarify the factors governing NFTR-driven tunneling-current generation and provide design guidelines for NFTR rectennas and sensors.
\end{abstract}

\maketitle

\section{Introduction}

Near-field thermal radiation (NFTR) provides a unique energy transfer pathway when two bodies are separated by a nanoscale gap. Unlike in conventional far-field radiation, the radiative exchange in this regime is dominated by evanescent waves, which enable heat transfer rates that exceed the blackbody limit \cite{Rytov1989,Polder1971,Carminati1999}. This enhanced heat transfer has been experimentally confirmed in various nanoscale gap systems \cite{Narayanaswamy2008,Rousseau2009,DeSutter2019}, motivating the development of near-field thermophotovoltaic (TPV) energy conversion to convert the high radiative heat flux into electrical power \cite{DiMatteo2001,Whale2002,Narayanaswamy2003,Laroche2006,Francoeur2011,Fiorino2018,Inoue2019,Lucchesi2021}. Both theoretical and experimental studies on near-field TPV systems have shown that reducing the emitter--cell gap can enhance radiative power transfer and electrical output. However, TPV energy conversion based on photovoltaic cells is intrinsically constrained by the cell bandgap because only photons with energies exceeding this bandgap can be converted into electron--hole pairs. This requirement generally favors high-temperature emitters and limits the complete utilization of low-temperature thermal radiation.

In response to this limitation, we consider direct current generation from NFTR through photon-assisted tunneling (PAT) in metal--insulator--metal (MIM) tunnel diodes. PAT describes the modulation of tunneling current under an oscillating voltage induced by incident electromagnetic radiation and has been studied since the seminal work by Tien and Gordon \cite{Tien1963}. It has also been experimentally demonstrated in tunnel junctions and related quantum devices \cite{Cai1990,Keay1995a,Keay1995b,Unterrainer1996,Matarrese1970,Yasuoka1978,Small1974,Ward2010,Joshi2016} and has recently attracted attention as a route for radiation-to-electricity conversion using optical rectennas \cite{Sharma2015,Davids2020,Matsuura2022}.

PAT differs from photovoltaic conversion in that it does not require the photon energy to exceed a semiconductor bandgap. Instead, the electromagnetic field associated with radiation induces a voltage component across the tunnel barrier, and the nonlinear tunneling current--voltage characteristic rectifies this oscillating perturbation. This feature renders PAT a promising mechanism for utilizing low-energy thermal photons, including those enhanced by the NFTR.

Although photon-assisted tunneling in MIM tunnel diodes has been widely studied under externally applied electromagnetic fields, current generation driven by NFTR remains less understood. In particular, unlike externally applied monochromatic fields, NFTR can be broadband and has a distance-dependent spectrum, and the resulting current is governed by the coupled effects of near-field absorption, the induced voltage across the tunnel barrier, and the rectification asymmetry of the barrier.

As part of this initial investigation, we developed a 1D analytical model for current generation from NFTR in a planar MIM tunnel diode. The analysis combines near-field heat-transfer calculations based on fluctuational electrodynamics \cite{Polder1971,Rytov1959,Francoeur2009,Legendre2023} with a tunneling current evaluation based on the PAT theory \cite{Tien1963,Tucker1979,Eliasson2001,Grover2011}. We examined how the vacuum gap, tunnel barrier profile, dielectric response of the tunnel layer, and emitter material determine the generated short-circuit current, and identified the design principles for NFTR-driven PAT devices.

\section{Theory of near-field thermal-radiation rectennae via photon-assisted tunneling}

\begin{figure}
\includegraphics[width=\columnwidth]{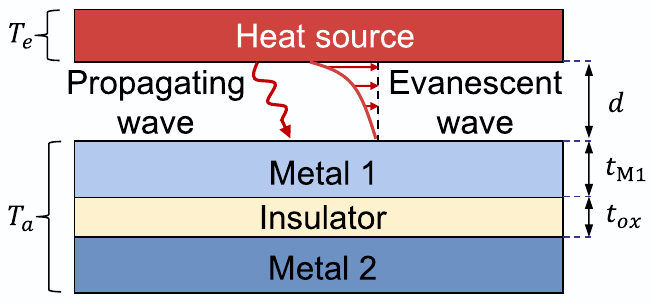}
\caption{Schematic of the metal--insulator--metal (MIM) diode illuminated by a hotter emitter. Here, $T_{e}$ and $T_{a}$ are the temperatures of the heat source and the MIM diode, $d$ is the vacuum gap, and $t_{\mathrm{M1}}$ and $t_{\mathrm{ox}}$ are the thicknesses of Metal 1 and the insulator, respectively.}
\label{fig:1}
\end{figure}

A comprehensive analysis of current generation from NFTR is provided herein, including an examination of the calculation method for NFTR transport between flat plates and the ensuing current generation via PAT. Previous studies \cite{Tien1963,Tucker1979,Eliasson2001,Grover2011} have established methods for analyzing PAT-induced current in the tunnel diode under incident electromagnetic waves. Although our analysis builds on this fundamental framework, the present work differs in its application to NFTR-driven current generation and in its systematic examination of the role of image-force effects and tunnel-layer dielectric properties in enhancing the PAT current. For completeness, we briefly summarize the methodology, emphasizing the calculation of the tunneling probability with image-force effects at the boundary of the MIM tunneling diode, and the influence of design parameters on the magnitude of the PAT current.

To elucidate the mechanism of current generation from NFTR, we employed a 1D MIM diode structure as the simulation model -- see Fig.~\ref{fig:1} for a typical configuration. The primary rationale for this choice lies in the inherent simplicity and suitability of such a planar geometry for analyzing the fundamental energy transfer phenomena in the near-field regime. A flat, layered architecture enables the precise modeling of local electromagnetic interactions and is particularly advantageous for isolating the essential role of PAT without the additional complexities introduced by 3D resonant structures or antenna elements. Therefore, the 1D MIM diode is not merely a computational convenience but a deliberate design choice that enables a transparent, physics-based understanding of the essential mechanisms governing NFTR conversion via PAT.

\subsection{Near-field thermal radiation in a MIM structure}

To model the thermal energy flux between the radiating material and the MIM diode, we utilized fluctuational electrodynamics, and therefore briefly remind how to compute the flux in a configuration with only 1D multilayer stacks of interest. In this case, the heat flux carried by the radiation in the $z$-direction corresponds to the $z$-component of the time-averaged Poynting vector:
\begin{equation}
q_{\omega}(z) = 2\mathrm{Re}\{\langle E_{x}H_{y}^{*} - E_{y}H_{x}^{*} \rangle\} .
\label{eq:1}
\end{equation}
Here, $E$ is the electric field, and $H^{*}$ is the complex conjugate of the magnetic field, with $\omega$ the angular frequency. The fluctuation-dissipation theorem allows determining the power radiated by a homogeneous piece of material of permittivity $\varepsilon$ and temperature $T$. It provides the time-averaged spatial correlation function of the radiating stochastic current density $j$ as follows:
\begin{equation}
\begin{split}
\langle j_{\alpha}(r',\omega)\, j_{\beta}(r'',\omega') \rangle
&= \frac{\varepsilon_{0}\mathrm{Im}(\varepsilon)}{\pi}\omega\cdot
\hbar\omega\, f_{\mathrm{BE}}(\omega,T) \\
&\quad \delta(r'-r'')\,\delta(\omega-\omega')\,\delta_{\alpha\beta}
\end{split}
\label{eq:2}
\end{equation}
Here, $\alpha$ and $\beta$ describe dimensions ($x$, $y$, or $z$), $\varepsilon_{0}$ is the vacuum permittivity, $\mathrm{Im}(\varepsilon)$ is the imaginary part of the dielectric function of the material (associated with losses), $\delta$ represents the Kronecker delta and $\hbar$ is the reduced Planck constant. $f_{\mathrm{BE}}$ is the Bose-Einstein distribution. All dielectric functions are assumed to be linear and local in this study. We relate the current fluctuations to the electromagnetic field in Eq.~(\ref{eq:1}) using Green's tensor. The electromagnetic field at any point $\mathbf{r}$ can be obtained using the dyadic Green's tensors $\overline{\overline{G}}$:
\begin{equation}
E(\mathbf{r},\omega) = i\omega\mu_{0}\int_{V}
\overline{\overline{G}}^{E}(\mathbf{r},\mathbf{r}',\omega)\cdot
j(\mathbf{r}',\omega)\, d^{3}\mathbf{r}' ,
\label{eq:3}
\end{equation}
\begin{equation}
H(\mathbf{r},\omega) = \int_{V}
\overline{\overline{G}}^{H}(\mathbf{r},\mathbf{r}',\omega)\cdot
j(\mathbf{r}',\omega)\, d^{3}\mathbf{r}' ,
\label{eq:4}
\end{equation}
where $V$ is the volume of the sources which emit thermal radiation. Combining Equations~(\ref{eq:1})--(\ref{eq:4}), one can express the monochromatic heat flux emitted by volume $V$ at position $z$:
\begin{equation}
\begin{split}
q_{\omega}(z) &= \frac{2\mathrm{Im}\,\varepsilon(\omega)}{\pi}
k_{0}^{2}\hbar\omega\, f_{\mathrm{BE}}(\omega,T)\cdot \\
&\quad \mathrm{Re}\Biggl\{ i\int_{V}\Bigl[
G_{x\alpha}^{E}(z,\mathbf{r}',\omega)\,
G_{y\alpha}^{H*}(z,\mathbf{r}',\omega) \\
&\qquad - G_{y\alpha}^{E}(z,\mathbf{r}',\omega)\,
G_{x\alpha}^{H*}(z,\mathbf{r}',\omega)
\Bigr] d^{3}\mathbf{r}' \Biggr\} .
\end{split}
\label{eq:5}
\end{equation}
Here, $k_{0} = \frac{\omega}{c} = \omega\sqrt{\varepsilon_{0}\mu_{0}}$ is the angular wavenumber of radiation in vacuum, $z$ is the position where the heat flux is estimated, and $\mathbf{r}'$ corresponds to a point of emission inside the emitting volume $V$. $\mu_{0}$ is the vacuum permeability and $c$ the speed of light in vacuum. In 1D, Green's tensors can be computed from their 2D Fourier transform:
\begin{equation}
\begin{split}
\overline{\overline{G}}(z,\mathbf{r}',\omega)
&= \frac{1}{(2\pi)^{2}}\int_{-\infty}^{+\infty}
\overline{\overline{g}}(k_{p},z,z',\omega) \\
&\quad e^{i\mathbf{k}_{\mathbf{p}}(\mathbf{R}-\mathbf{R}')}\,
d\mathbf{k}_{\mathbf{p}} ,
\end{split}
\label{eq:6}
\end{equation}
where $\overline{\overline{g}}$ is the Weyl representation of Green's tensor, $\mathbf{R}$ and $\mathbf{R}'$ the in-plane positions ($\mathbf{r} = \mathbf{R} + z\mathbf{e}_{\mathbf{z}}$) and $\mathbf{k}_{\mathbf{p}}$ the in-plane component of the wavevector. The final expression of the net heat flux can be rewritten as follows:
\begin{equation}
q_{\omega} = \frac{\hbar\omega}{4\pi^{2}}
\left(f_{\mathrm{BE},i}-f_{\mathrm{BE},j}\right)
\int_{0}^{+\infty}\tau_{ij}(\omega,k_{p})\,k_{p}\,dk_{p} .
\label{eq:7}
\end{equation}
Here, $\tau_{ij}(\omega,k_{p})$ is the slab-to-slab transmission coefficient \cite{Francoeur2009,Legendre2023}. Considering that $i$ represents the emitting layer, $\tau_{ij}$ can be computed as $\tau(\omega,k_{p},z_{j}) - \tau(\omega,k_{p},z_{j+1})$, where the energy absorbed by slab $j$ is given by the difference between the incoming and outgoing radiation. In Eq.~(\ref{eq:7}), one can observe the difference between Bose-Einstein distributions, which leads to a zero net flux if temperatures $T_{i}$ and $T_{j}$ are equal (note that $f_{\mathrm{BE},i} = f_{\mathrm{BE}}(T_{i})$ for the sake of brevity). It is also worth noting that the devices considered here are not pn/pin junctions and that we do not need to consider the generalized Bose-Einstein distribution as put forward by W\"urfel \cite{Wurfel1982}: there is no chemical potential for photons in $f_{\mathrm{BE}}(\omega,T) = 1/(\exp(\hbar\omega/k_{B}T) - 1)$, where $k_{B}$ is Boltzmann's constant.

\subsection{Tunneling current calculation using the transfer matrix method}

Electric field oscillations induced by NFTR transport give rise to tunneling currents within MIM tunneling diodes. Let us first remind how a tunneling-diode works in absence of illumination due to a temperature difference (emitter and MIM diode are at the same temperature). Typically, rectification is caused by an asymmetry between the barrier heights $\varphi_{i}\ (i = L,R)$ at the interfaces with Metal 1 (L) and Metal 2 (R), which are determined by the work functions of the two metals and the electron affinity (EA) of the insulator. In this study, a rigorous quantum mechanical analysis based on the 1D Schr\"odinger equation was conducted using the transfer matrix method (TMM), because it can directly treat arbitrary barrier profiles, eliminating approximations required in the Wentzel--Kramers--Brillouin (WKB) method which fail when the electron energy approaches or exceeds the barrier height. When a bias voltage $V_{\mathrm{DC}}$ is applied to one electrode (Metal 1), the total current density is calculated as the difference between the currents flowing from the counterpart electrode (Metal 2) to Metal 1 and in the opposite direction, described as follows:
\begin{equation}
\begin{split}
&j_{0}(V_{\mathrm{DC}}) = j_{2\rightarrow 1} - j_{1\rightarrow 2} \\
&\quad = \frac{4\pi m^{*}e}{h^{3}}
\int_{0}^{\infty} T_{E}(E_{z})
\biggl[\int_{E_{z}}^{\infty}
f_{\mathrm{FD},2}(E-eV_{\mathrm{DC}}) \\
&\qquad - f_{\mathrm{FD},1}(E)\,dE\biggr] dE_{z}
\end{split}
\label{eq:8}
\end{equation}
where $h$, $m^{*}$, and $e$ are the Planck's constant, electron effective mass, and electron charge, respectively. $f_{\mathrm{FD}}$ represents the Fermi distribution, which is described as
\begin{equation}
f_{\mathrm{FD}} = \frac{1}{\exp\left(\dfrac{E-E_{f}}{k_{B}T}\right)+1}
\label{eq:9}
\end{equation}
where $E$ and $E_{f}$ are the electron energy and Fermi level, respectively. $T_{E}$ is the electron transmission function across the barrier, which depends on both the transverse and normal momentum components but has been rewritten as a function of total and transverse energy components of the electron $E$ and $E_{z}$. The formula can be further developed by performing the integral over $E$ analytically, so that:
\begin{equation}
\begin{split}
j_{0}(V_{\mathrm{DC}})
&= A_{0}T^{2}\int_{0}^{\infty}
T_{E}(\tilde{E}_{z},\tilde{V}_{\mathrm{DC}}) \\
&\quad \cdot\ln\left(
\frac{1+e^{-\tilde{E}_{z}}}{1+e^{-(\tilde{E}_{z}+e\tilde{V})}}
\right) d\tilde{E}_{z}
\end{split}
\label{eq:10}
\end{equation}
where $A_{0} = (4\pi m^{*}k_{B}^{2}\, e)/h^{3}$ is the Richardson constant and $\tilde{x} = \frac{x}{k_{B}T}$. This highlights the thermionic nature of the tunneling current.

In this study, the tunneling probability of electrons moving in the $z$-direction, expressed as $T(E_{z})$, is obtained using the TMM \cite{Eliasson2001,Ando1987,Hashem2013}. First, the 1D Schr\"odinger equation is solved using the spatial coordinate $z$ with the electron wavefunction
\begin{equation}
\psi(z) = Ae^{ikz} + Be^{-ikz} ,\quad
k = \sqrt{\frac{2m^{*}\{E-V(z)\}}{\hbar^{2}}} .
\label{eq:11}
\end{equation}
Here, $A$ and $B$ are constants representing the amplitudes of the right-moving ($e^{ikz}$) and left-moving ($e^{-ikz}$) waves, respectively, $E$ is the energy of the electron, and $V(z)$ is the barrier local height. $V(z)$ is determined by the work function of each metal and the electron affinity of the tunneling barrier.

\begin{figure}[tbp]
\includegraphics[width=\columnwidth]{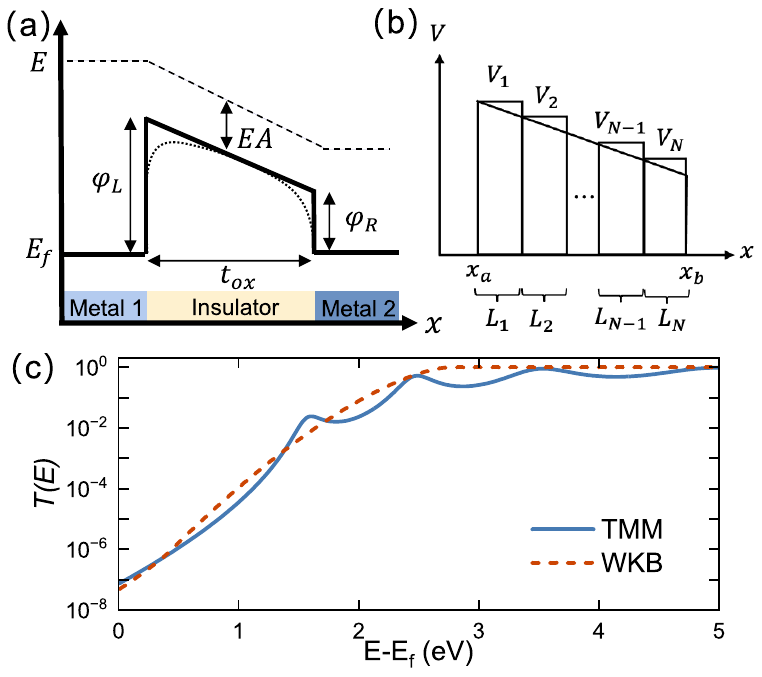}
\caption{(a) Schematic of the barrier structure of a metal--insulator--metal (MIM) diode. The barrier height is determined by the work functions of the two metals and electron affinity of the insulator. The dotted line shows the barrier with the image-force correction. The dashed line indicates the vacuum level. (b) Transfer matrix method (TMM): the barrier is discretized in segments of the barrier height $V_{n}$ and lengths $L_{n}$ ($n\in[1,N]$). (c) Comparison of the tunneling probability of an electron from Metal 1 to Metal 2, as a function of the electron energy relative to the Fermi level, $E - E_{f}$, calculated using the TMM and the Wentzel--Kramers--Brillouin (WKB) method. The barrier heights are $\varphi_{L} = 1.75$~eV and $\varphi_{R} = 0.43$~eV, the tunnel-layer thickness is 3~nm, a bias voltage of 1.0~V is applied to Metal 1, the effective mass is $0.2\,m_{e}$, and the image force is not included.}
\label{fig:2}
\end{figure}

A rigorous analysis is required to include the effect of the image potential at the interface between the metal electrode and the tunnel layer. Ensuring the validity of the electric field generated by charges within the electrode requires the implementation of a virtual charge within the tunneling layer, thereby reducing the tunnel barrier height near the interface \cite{Simmons1963}. The modified barrier shape, considering the image force potential assuming the metallic layers as perfect conductors, is illustrated by the dotted line in Fig.~\ref{fig:2}(a) and is given by $V(z) - IF(z)$, where
\begin{equation}
IF(z) = 1.15\ln(2)\frac{e^{2}}{8\pi\varepsilon_{r}\varepsilon_{0}}
\frac{t_{\mathrm{ox}}}{z(t_{\mathrm{ox}}-z)} .
\label{eq:12}
\end{equation}
Here, $\varepsilon_{r}$ is the static relative permittivity of the insulator and $t_{\mathrm{ox}}$ is the thickness of the tunneling layer.

In the TMM, the tunneling barrier is considered a combination of many segments (Fig.~\ref{fig:2}(b)), and the wavefunction is described at each position using matrix equations. A brief description is provided by the following equations. Based on Eq.~(\ref{eq:11}), the total reflection on the left side of the barrier ($x_{a}$) and the transmission coefficients on the right side ($x_{b}$) are derived from the product of continuous matrices:
\begin{equation}
\begin{bmatrix} 1 \\ r \end{bmatrix}
= M(x_{b},x_{a})
\begin{bmatrix} t \\ 0 \end{bmatrix}
\label{eq:13}
\end{equation}
\begin{equation}
\begin{split}
M(x_{b},x_{a}) &=
M_{s}(k_{0},k_{N})\,M_{0}(k_{N},L_{N}) \\
&\quad M_{s}(k_{N},k_{N-1})\cdots M_{0}(k_{2},L_{2}) \\
&\quad M_{s}(k_{2},k_{1})\,M_{0}(k_{1},L_{1})\,M_{s}(k_{1},k_{0})
\end{split}
\label{eq:14}
\end{equation}
\begin{equation}
M_{0}(k,L) =
\begin{bmatrix}
e^{ikL} & 0 \\
0 & e^{-ikL}
\end{bmatrix}
\label{eq:15}
\end{equation}
\begin{equation}
M_{s}(k_{+},k_{-}) = \frac{1}{2}
\begin{bmatrix}
1+\dfrac{k_{-}}{k_{+}} & 1-\dfrac{k_{-}}{k_{+}} \\[4pt]
1-\dfrac{k_{-}}{k_{+}} & 1+\dfrac{k_{-}}{k_{+}}
\end{bmatrix}
\label{eq:16}
\end{equation}
\begin{equation}
k_{n} = \sqrt{\frac{2m^{*}(E-V_{n})}{\hbar^{2}}}
\label{eq:17}
\end{equation}
Here, the barrier between $x_{a}$ and $x_{b}$ is divided into $N$ segments, as shown in Fig.~\ref{fig:2}(b), and the $n$-th segment has a length $L_{n}$ and a constant barrier height $V_{n}$. In each segment, the wavefunction is given by Eq.~(\ref{eq:11}) with $k = k_{n}$. $M_{0}$ describes the propagation through a segment, and $M_{s}$ is obtained from the continuity of $\psi$ and $d\psi/dz$ at the boundary between adjacent segments. The wavenumber $k_{0}$ corresponds to the metal electrodes on both sides, where $V = 0$. $V_{n}$ is measured from the Fermi level and is obtained from the linear profile between $\varphi_{L}$ and $\varphi_{R}$, with the bias $V_{\mathrm{DC}}$ added to the barrier height on one side, minus the image force of Eq.~(\ref{eq:12}). Where this value falls below the Fermi level near the interfaces, $V_{n}$ is set to zero.

Therefore, the electron wave reflectance and transmittance can be obtained from
\begin{equation}
R_{e} = |r|^{2} ,\quad T_{e} = |t|^{2} .
\label{eq:18}
\end{equation}
$T_{e}$ is then substituted into Eq.~(\ref{eq:8}), from which the tunneling current density can be calculated. Fig.~\ref{fig:2}(c) shows the tunneling probabilities calculated using the TMM and the commonly employed WKB approximation. In Fig.~\ref{fig:2}, the barrier heights of metals 1 and 2 are 1.75 and 0.43~eV, respectively, with a bias voltage of 1.0~V applied to metal 1. The image force was not included, and the effective mass $m^{*}$ was set to $0.2\,m_{e}$, where $m_{e}$ is the electron mass. While the WKB method requires approximations when the electron energy exceeds the barrier height, the TMM provides higher accuracy as it is a numerical method that describes exactly the potential shape. Fig.~\ref{fig:2}(c) shows the difference for a very large barrier height. Note the logarithmic scale in ordinate.

\subsection{Current generation via photon assisted tunneling}

Upon the entry of light into a tunnel junction, the wave-like nature of light induces a bias between the electrodes on either side of the tunnel layer. This perturbation modifies the wave function of the tunneling electrons, thereby modulating the tunneling current. This phenomenon is referred to as PAT. Various studies have reported analytical solutions for this semiclassical phenomenon \cite{Tien1963,Tucker1979,Eliasson2001,Grover2011,Ando1987,Davids2018,Shank2018,Joshi2013}. The following discussion reminds the underlying mechanisms and investigates the dependence of the current magnitude on the relevant parameters.

When a rectenna converts high-frequency thermal radiation, such as infrared light, the PAT current follows a semiclassical theory. Considering that a rectenna is illuminated by a thermal source inducing an input alternating voltage $V_{\omega}$ and that the rectenna diode is also subjected to a bias voltage $V_{\mathrm{DC}}$, the overall applied voltage across the tunneling barrier can be expressed as
\begin{equation}
V_{\mathrm{diode}} = V_{\mathrm{DC}} + V_{\omega}\cos(\omega t) .
\label{eq:19}
\end{equation}
In one of the semiclassical theory implementations (note the equivalent alternative where the field is applied to the tunneling layer within the Bardeen formalism \cite{Davids2018}), $V_{\omega}$ is included in the time-dependent term of the Hamiltonian of one of the contacts:
\begin{equation}
H = H_{0} + eV_{\omega}\cos(\omega t) .
\label{eq:20}
\end{equation}
Considering harmonic perturbation, the time-dependent term of the wave function is given by
\begin{equation}
\psi(x,y,z,t) = f(x,y,z)\,e^{-\frac{iEt}{\hbar}}W(t) .
\label{eq:21}
\end{equation}
The time-dependent Schr\"odinger equation leads to
\begin{equation}
W(t) = \exp\left(
-\frac{ie}{\hbar}\int dt'\, V_{\omega}\cos(\omega t')
\right) .
\label{eq:22}
\end{equation}
The wave function can be expressed using Bessel functions $J_{n}$ in the Jacobi--Anger expansion:
\begin{equation}
\begin{split}
\psi(x,y,z,t) &= f(x,y,z)
\sum_{n=-\infty}^{\infty}
J_{n}\!\left(\frac{eV_{\omega}}{\hbar\omega}\right) \\
&\quad e^{-\frac{i(E+n\hbar\omega)t}{\hbar}} .
\end{split}
\label{eq:23}
\end{equation}
The general expression of the static PAT current density under illumination using the semiclassical theory is as follows:
\begin{equation}
j_{\mathrm{illum}} = \sum_{n=-\infty}^{\infty}
J_{n}^{2}(\alpha)\,
j_{0}\!\left(V_{\mathrm{DC}}+\frac{n\hbar\omega}{e}\right)
\label{eq:24}
\end{equation}
where
\begin{equation}
\alpha = \frac{eV_{\omega}}{\hbar\omega} .
\label{eq:25}
\end{equation}
When the approximation $\alpha \ll 1$ can be made, the squares of the Bessel function $J_{n}^{2}(\alpha)$ decrease rapidly with $\alpha$. Therefore, we only need to consider $J_{0}(\alpha) \approx 1 - \frac{\alpha^{2}}{4}$ and $J_{\pm 1}(\alpha) \approx \frac{\alpha}{2}$. In this case the final form of the static current density under illumination is (at second order in $\alpha$):
\begin{equation}
\begin{split}
j_{\mathrm{illum,DC}} &= j_{0}(V_{\mathrm{DC}}) \\
&\quad + \frac{\alpha^{2}}{4}\biggl[
j_{0}\!\left(V_{\mathrm{DC}}+\frac{\hbar\omega}{e}\right) \\
&\qquad + j_{0}\!\left(V_{\mathrm{DC}}-\frac{\hbar\omega}{e}\right)
- 2j_{0}(V_{\mathrm{DC}}) \biggr] .
\end{split}
\label{eq:26}
\end{equation}
This demonstrates that illumination leads to a static current $\Delta j_{\mathrm{illum,DC}}$ in addition to $j_{0}$. Ref.~\cite{Joshi2013} showed that the total static current under illumination can be determined graphically from the unilluminated current $j_{0}$. The rectification mechanism can be well understood if one further considers that $\hbar\omega/e \ll V_{\mathrm{DC}}$ (condition not necessarily met but very instructive) and Taylor-expands then $j_{0}$ at second order, which leads to
\begin{equation}
j_{\mathrm{illum,DC}} = j_{0}(V_{\mathrm{DC}})
+ \frac{1}{4}\frac{d^{2}j_{0}}{dV^{2}}(V_{\mathrm{DC}})
\cdot V_{\omega}^{2} .
\label{eq:27}
\end{equation}
The second derivative is typical from rectification mechanisms: it underlines the requirement of asymmetry of the unilluminated IV curve in order to get a current associated with illumination (second term of Eq.~(\ref{eq:27})). The previous derivation is valid for a monochromatic illumination, which differs from that of a thermal source that is broadband. In the broadband illumination case, Eq.~(\ref{eq:27}) is modified as follows:
\begin{equation}
j_{\mathrm{illum,DC}} = j_{0}(V_{\mathrm{DC}})
+ \frac{1}{4}\frac{d^{2}j_{0}}{dV^{2}}
\int_{0}^{\infty}\langle V_{\omega}^{2}\rangle\, d\omega ,
\label{eq:28}
\end{equation}
where the term under the integral is provided by fluctuational electrodynamics.

Moving back to the general case of broadband illumination where the condition $\frac{\hbar\omega}{e} \ll V_{\mathrm{DC}}$ is not met, the units of $V_{\omega}$ are V.(rad.s$^{-1}$)$^{-1/2}$ and the static power dissipated or harvested is given by
\begin{equation}
\begin{split}
p_{\mathrm{illum,DC}}
&= V_{\mathrm{DC}}\cdot j_{\mathrm{illum,DC}} \\
&= V_{\mathrm{DC}}\cdot j_{0}(V_{\mathrm{DC}}) \\
&\quad + V_{\mathrm{DC}}\cdot\int_{0}^{\infty}
\frac{1}{4}e^{2}\frac{\langle V_{\omega}^{2}\rangle}{(\hbar\omega)^{2}} \\
&\quad \biggl[
j_{0}\!\left(V_{\mathrm{DC}}+\frac{\hbar\omega}{e}\right)
+ j_{0}\!\left(V_{\mathrm{DC}}-\frac{\hbar\omega}{e}\right) \\
&\quad - 2j_{0}(V_{\mathrm{DC}}) \biggr] d\omega ,
\end{split}
\label{eq:29}
\end{equation}
where the second term $V_{\mathrm{DC}}\Delta j_{\mathrm{illum,DC}}$ is the power harvested into the rectenna. The device can produce electrical power if $p_{\mathrm{illum,DC}} < 0$, i.e. if (i) $V_{\mathrm{DC}} < 0$ and (ii) $j_{0} + \Delta j_{\mathrm{illum,DC}}$ stays positive. In contrast to (thermo)photovoltaics (fourth-quadrant in an IV plot as $V > 0$ and $j < 0$) the present device is a second-quadrant energy harvester, i.e. a thermoradiative one, as highlighted in Ref.~\cite{Joshi2013}. Note that here we have not addressed the electrical load of the rectenna and therefore no optimization is conducted: this shall be the core of another work.

In the following we focus on the case of the short-circuit current where $V_{\mathrm{DC}} = 0$ ($j_{\mathrm{illum,DC,sc}}$ is written $j_{\mathrm{sc}}$ for the sake of brevity).

Note that, in Appendix, we demonstrate that a stochastic tunnel current $j_{\mathrm{illum,AC}}$ is also generated in addition to $\Delta j_{\mathrm{illum,DC}}$ within the MIM junction.

\subsection{Electron tunneling assisted by fluctuating near fields}

In order to exploit $j_{\mathrm{illum,DC}}$ or the power in Eq.~(\ref{eq:29}) we need to estimate the spectral AC voltage bias $V_{\omega}$ associated with the incident thermal radiation. The insulator thickness is thin enough so that the alternating voltage $V_{\omega}$ may be obtained by multiplying the electric field with the thickness ($\overrightarrow{E} = -\overrightarrow{\nabla}V$):
\begin{equation}
\langle V_{\omega}^{2} \rangle
= \langle \left| E(\omega) \right|^{2} \rangle\, t_{\mathrm{ox}}^{2} .
\label{eq:30}
\end{equation}
The final expression for the current generated by illumination is as follows:
\begin{equation}
\begin{split}
\Delta j_{\mathrm{illum,DC}}
&= \frac{1}{4}\int_{0}^{\infty}
e^{2}\frac{\langle\left|E(\omega)\right|^{2}\rangle\, t_{\mathrm{ox}}^{2}}{(\hbar\omega)^{2}} \\
&\quad \bigl[
j_{0}(\tilde{V}_{\mathrm{DC}},\tilde{\omega})
+ j_{0}(\tilde{V}_{\mathrm{DC}},-\tilde{\omega}) \\
&\qquad - 2j_{0}(V_{\mathrm{DC}})
\bigr] d\omega ,
\end{split}
\label{eq:31}
\end{equation}
with the notation $j_{0}(\tilde{V}_{\mathrm{DC}},\tilde{\omega}) = j_{0}\!\left(V_{\mathrm{DC}}+\frac{\hbar\omega}{e}\right)$, and the $j_{0}$ dependence on the oxide material and thickness has been omitted for conciseness.

It is interesting to note that the current depends on the square of the electric field, and to compare it with the local absorption $P$. Absorption is typically computed numerically by the local derivative of the Poynting vector (Eqs.~(\ref{eq:1}),(\ref{eq:7})):
\begin{equation}
P(z) = -\int \frac{dq_{\omega}(z)}{dz}\, d\omega ,
\label{eq:32}
\end{equation}
but it can also be derived analytically as
\begin{equation}
P(z) = \int \langle \overrightarrow{j}(\omega)\cdot\overrightarrow{E}(\omega) \rangle\, d\omega .
\label{eq:33}
\end{equation}
Inserting the local Ohm law, the local spectral absorption per unit angular frequency (assumed independent of position $z$ due to the thinness of the layer) in the oxide layer is
\begin{equation}
\begin{split}
P_{\omega}
&= \frac{1}{2}\mathrm{Re}\!\left(\overrightarrow{j}^{*}\cdot\overrightarrow{E}\right) \\
&= \frac{\varepsilon_{0}\mathrm{Im}(\varepsilon_{\mathrm{ox}})\,\omega}{2}
\langle \left| E(\omega) \right|^{2} \rangle .
\end{split}
\label{eq:34}
\end{equation}
In contrast to the absorbed power (Eq.~(\ref{eq:34})), the PAT current (Eq.~(\ref{eq:31})) does not show a clear proportionality to the imaginary part of the permittivity in the insulator $\mathrm{Im}(\varepsilon_{\mathrm{ox}})$, while this is typically the case for radiative heat transfer or thermophotovoltaics.

One note is in order here: Eq.~(\ref{eq:30}) requires intuitively the field under consideration to be the transverse one. Ref.~\cite{Tien1963} discussed the difference and similarity between fields parallel and perpendicular to the interface related to PAT. Here, we do not include polarization effects on PAT - this could be the object of further studies, similarly to what was done for inelastic light emission from electron tunneling. In practice, we therefore benefitted from a numerical code computing the absorbed power $P_{\omega}$ in the tunneling layer, which is obtained from the difference of the local Poynting vector $q_{\omega}$ between the top and bottom interfaces of the layer divided by its thickness, in order to compute the current:
\begin{equation}
\begin{split}
\langle V_{\omega}^{2} \rangle
&= \langle \left| E(\omega) \right|^{2} \rangle\, t_{\mathrm{ox}}^{2} \\
&= \frac{2P_{\omega}}{\varepsilon_{0}\mathrm{Im}(\varepsilon_{\mathrm{ox}})\omega}\,
t_{\mathrm{ox}}^{2} ,
\end{split}
\label{eq:35}
\end{equation}
which was inserted in Eq.~(\ref{eq:31}). The tunneling layer was treated as optically thin in the thickness direction so that the field can be represented by its thickness-averaged value.

Under the short-circuit condition ($V_{\mathrm{DC}} = 0$), the current density in Eq.~(\ref{eq:31}) can be written compactly by introducing two factors:
\begin{equation}
j_{\mathrm{sc}} = \int_{0}^{\infty} j_{\mathrm{sc},\omega}\, d\omega ,
\quad
j_{\mathrm{sc},\omega} = \frac{1}{4} F(\omega) B(\omega)
\label{eq:36}
\end{equation}
where
\begin{equation}
\begin{split}
F(\omega)
&= \left(\frac{e}{\hbar\omega}\right)^{2}\langle V_{\omega}^{2}\rangle \\
&= \frac{2e^{2}t_{\mathrm{ox}}^{2}P_{\omega}}{\varepsilon_{0}\mathrm{Im}(\varepsilon_{\mathrm{ox}})\hbar^{2}\omega^{3}}
\end{split}
\label{eq:37}
\end{equation}
and
\begin{equation}
B(\omega) = j_{0}\!\left(\frac{\hbar\omega}{e}\right)
+ j_{0}\!\left(-\frac{\hbar\omega}{e}\right)
\label{eq:38}
\end{equation}
because $j_{0}(0) = 0$. We refer to $F(\omega)$ as the field factor and to $B(\omega)$ as the barrier factor. $F(\omega)$ is determined by the autocorrelation of the electromagnetic field in the tunnel layer and depends on the emitter, the vacuum gap, and the dielectric function and thickness of the tunnel layer, but not on the barrier profile. In contrast, $B(\omega)$ is determined only by the current--voltage characteristic of the diode at the effective biases $\pm\hbar\omega/e$ and can be either positive or negative. Therefore, the sign of the spectral short-circuit current density $j_{\mathrm{sc},\omega}$ is determined by $B(\omega)$. Note that $F(\omega)$ is proportional to $P_{\omega}/(\mathrm{Im}(\varepsilon_{\mathrm{ox}})\omega^{3})$, whereas the photon absorption rate relevant to (thermo)photovoltaic devices is proportional to $P_{\omega}/\omega$.

\section{Numerical study of near-field thermal radiation assisted electron tunneling current}

\subsection{Analysis of current generation in an existing MIM diode}

To demonstrate current generation from NFTR, we first examined a Pt/TiO$_{2}$/Ti MIM tunnel diode (Fig.~\ref{fig:1}, with Pt, TiO$_{2}$, and Ti as Metal 1, the insulator, and Metal 2, respectively). This material combination provides a strongly asymmetric tunnel barrier because of the work function difference between Pt and Ti; the tunneling characteristics of the diode are consistent with those of a previous MIM diode investigated by some of us \cite{Matsuura2019,Liu2023}. TiO$_{2}$ was also used as the heat source material in the baseline calculation because polar dielectrics can support surface phonon-polariton modes that typically enhance near-field coupling. This analysis enabled us to clarify the effect of the gap size, tunnel-layer thickness, heat-source temperature, and top-electrode thickness on the generated PAT current.

\begin{figure}
\includegraphics[width=\columnwidth]{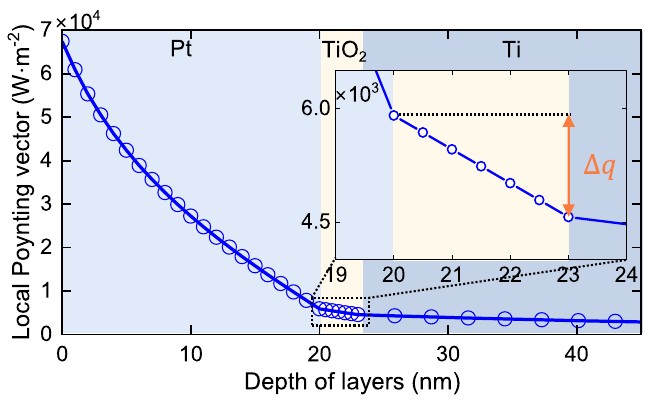}
\caption{Frequency-integrated local Poynting vector as a function of depth in the Pt/TiO$_{2}$/Ti structure with a TiO$_{2}$ heat source at 600~K. The gap size between the heat source and the surface of the top electrode is 10~nm. The inset shows the local Poynting vector calculated at points within the insulating layer. The difference $\Delta q$ between the top and bottom interfaces of the TiO$_{2}$ layer, divided by its thickness $t_{\mathrm{ox}}$, gives the power absorbed per unit volume in the tunnel layer.}
\label{fig:3}
\end{figure}

The Poynting vector is shown in Fig.~\ref{fig:3} as a function of depth in the MIM device. We remind that absorption in a layer is computed as the local Poynting vector difference between the top and bottom surfaces of the insulator layer, divided by the layer thickness. As the local Poynting vector decreases linearly in the insulating layer (inset of Fig.~\ref{fig:3}), the absorbed power density (Eq.~(\ref{eq:32})), and thus $|E(\omega)|^{2}$ (Eq.~(\ref{eq:34})), is uniform across the layer. It is therefore confirmed that the potential difference $V_{\omega}$ in Eq.~(\ref{eq:30}) can be approximately expressed as the product of the electric field $E(\omega)$ and the insulator thickness $t_{\mathrm{ox}}$. It is striking that in this configuration absorption takes mostly place in the top electrode, and that only limited power is dissipated in the tunneling oxide layer.

\begin{figure*}
\includegraphics[width=\textwidth]{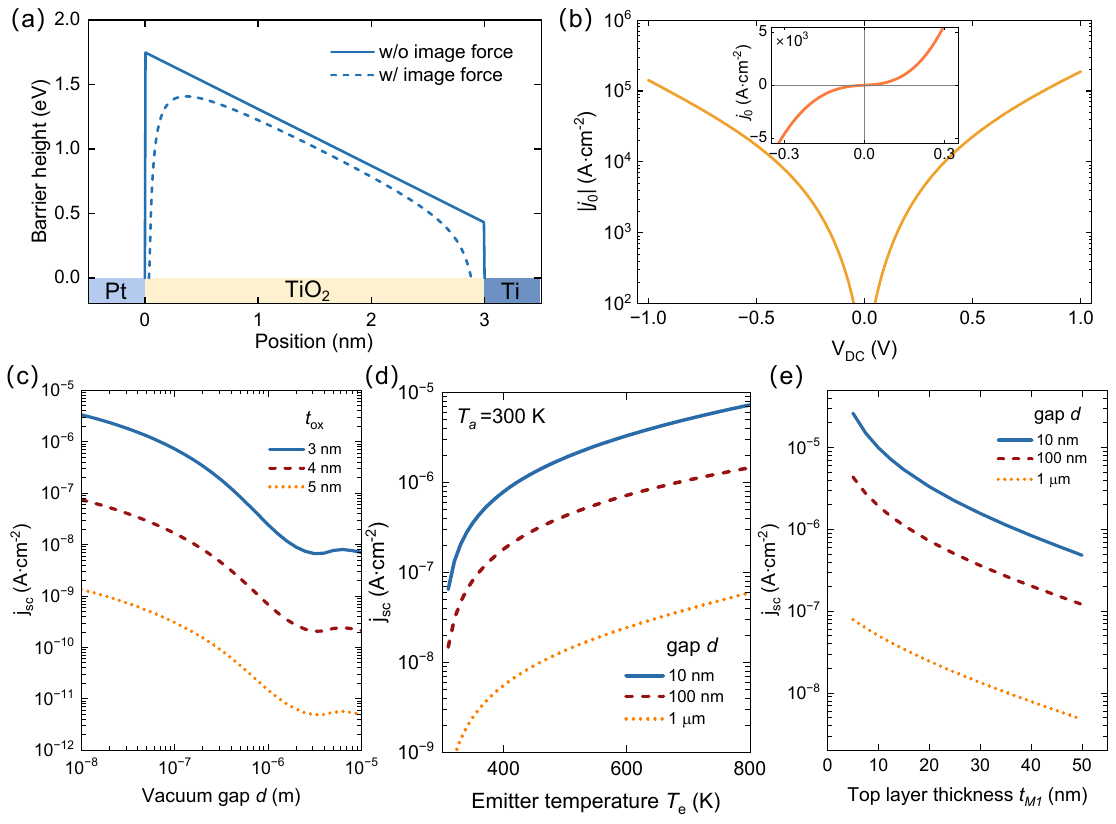}
\caption{Current generation from near-field thermal radiation (NFTR) in the Pt/TiO$_{2}$/Ti metal--insulator--metal (MIM) diode with a TiO$_{2}$ heat source. (a) Calculated barrier height with and without image-force correction. The tunnel-layer thickness is 3~nm, and the dielectric constant used for the image-force calculation is 10. (b) Current density calculated using the transfer matrix method (TMM) with the image-force correction in the unilluminated case (emitter at room temperature). The electron effective mass is $0.2\,m_{e}$. The inset shows the same result on a linear scale. (c) Gap dependence of the short-circuit current density for different tunnel-layer thicknesses. The top Pt layer is fixed at 20~nm, and the heat-source temperature is 600~K. (d) Temperature dependence of the generated current for different gap sizes. (e) Dependence of the generated current on the top-metal thickness. The device temperature is fixed at 300~K.}
\label{fig:4}
\end{figure*}

We next report on the IV characteristics (see Fig.~\ref{fig:4}(a,b)) and the short-circuit current under illumination. The asymmetry of the IV characteristic is shown on a linear scale in the inset of Fig.~\ref{fig:4}(b). The generated short-circuit current increases significantly with decreasing vacuum gap, reflecting NFTR enhancement in the near-field regime (Fig.~\ref{fig:4}(c)). The tunnel layer thickness also has considerable influence. Although a thinner tunnel layer absorbs less energy, it increases the tunneling probability, leading to a significantly higher PAT current, in spite of decreasing the electric field-induced voltage across the barrier. The small dip observed near the transition between the near- and far-field regimes originates from the interference effects in the layered structure. Figure~\ref{fig:4}(d) shows that the current generation persists even at moderate heat-source temperatures. The diode temperature being fixed at 300~K, the current decreased by approximately one order of magnitude with decreasing heat-source temperature from 800 to 400~K. The thickness of the top metal layer is another important design parameter (Fig.~\ref{fig:4}(e)). A thinner top electrode enables more near-field radiation to reach the tunnel layer; however, we note that it may also increase the electrical resistance and Joule loss (not included in the current analysis). Therefore, selecting the top electrode thickness requires a trade-off among optical transmission, absorption in the electrodes, and electrical conduction.

\subsection{Effect of tunnel barrier height}

\begin{figure*}
\includegraphics[width=\textwidth]{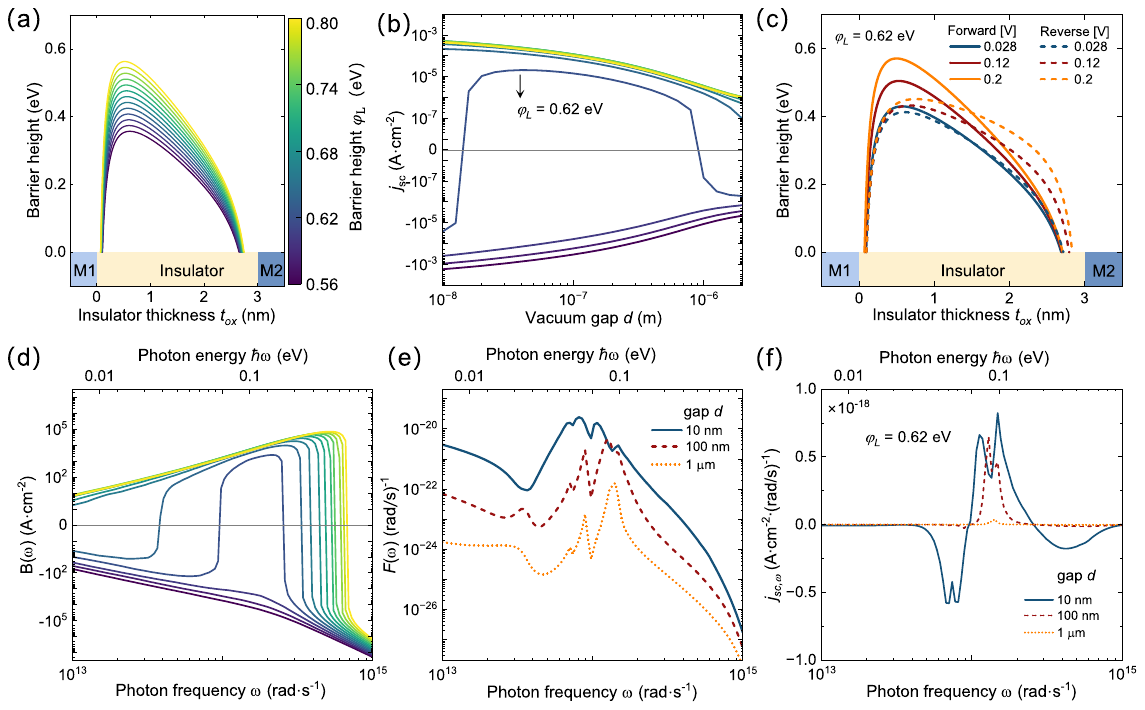}
\caption{Effect of tunnel-barrier height on the sign and magnitude of the generated current. The barrier profiles are representative lower-barrier structures, while the absorbed near-field thermal radiation (NFTR) is calculated using the Pt/TiO$_{2}$/Ti optical structure with a TiO$_{2}$ heat source. (a) Model barrier profiles for $\varphi_{L} = 0.56$--$0.80$~eV and $\varphi_{R} = \varphi_{L}/4$. The color scale is common to (a), (b), and (d). (b) Gap dependence of the short-circuit current density for different barrier heights. (c) Barrier profile for $\varphi_{L} = 0.62$~eV under forward and reverse effective biases of 0.028, 0.12, and 0.2~V. (d) Barrier factor $B(\omega)$ (Eq.~(\ref{eq:38})) for different barrier heights. (e) Field factor $F(\omega)$ (Eq.~(\ref{eq:37})) for representative gap sizes. (f) Spectral short-circuit current density $j_{\mathrm{sc},\omega}$ for $\varphi_{L} = 0.62$~eV and representative gap sizes. The total short-circuit current is obtained by integrating the spectral contribution over the frequency.}
\label{fig:5}
\end{figure*}

The dependence of the photogenerated short-circuit current on the tunnel barrier height was evaluated through a series of model barrier profiles. The absolute barrier heights (without image force) were varied ($\varphi_{L} = 0.56$--$0.80$~eV in steps of 0.02~eV) while maintaining the same left-to-right barrier-height ratio as that of the Pt/TiO$_{2}$/Ti tunnel diode ($\varphi_{R} = \varphi_{L}/4$, Fig.~\ref{fig:5}(a)). Thus, the degree of barrier asymmetry remained unchanged; only the overall barrier height was modified. In all cases, the near-field absorption was calculated for the Pt/TiO$_{2}$/Ti structure with a TiO$_{2}$ heat source. Therefore, the field factor $F(\omega)$ is common to all the barriers, and only the barrier factor $B(\omega)$ changes with the barrier height.

Figure~\ref{fig:5}(b) shows the gap dependence of the short-circuit current density for these barriers. The calculated short-circuit current density revealed that a reduction in barrier height does not simply lead to a monotonic increase in the PAT current. Reducing the barrier height to $\varphi_{L} = 0.70$~eV increased the current by more than two orders of magnitude compared with that of the Pt/TiO$_{2}$/Ti diode (Fig.~\ref{fig:4}(c)) because of the enhanced tunneling probability (Fig.~\ref{fig:5}(b)). However, a further reduction in the barrier height resulted in a change in the current behavior. For $\varphi_{L} = 0.62$~eV, the short-circuit current changed sign when the vacuum gap was lower than approximately 15~nm, and changed sign again at approximately 1~\textmu m (Fig.~\ref{fig:5}(b)). For the still lower barriers ($\varphi_{L} \le 0.60$~eV), the current flowed in the negative direction over the entire gap range. These results indicate that the barrier height controls not only the magnitude of the photogenerated current but also the direction of rectification.

This behavior can be understood from the PAT current expression in Eqs.~(\ref{eq:36})--(\ref{eq:38}). At zero external bias ($V_{\mathrm{DC}} = 0$), the photogenerated current is determined by the difference between the tunneling currents $j_{0}$ evaluated at effective biases corresponding to photon absorption and emission, $+\hbar\omega/e$ and $-\hbar\omega/e$. Therefore, the effect of the field can be interpreted as an effective bias across the tunnel barrier. Consequently, the current generated by the photons at each angular frequency is governed by the rectification property of the diode at the corresponding effective bias. Because $F(\omega)$ is positive and common to all the barriers, the sign of the spectral current is determined by $B(\omega)$ (Eq.~(\ref{eq:36})). To clarify this, we plotted the barrier factor $B(\omega)$ defined in Eq.~(\ref{eq:38}) as a function of the angular frequency (Fig.~\ref{fig:5}(d)). For $\varphi_{L} = 0.70$~eV, the rectification direction remained positive over most of the relevant frequency range, with reversal occurring only at high angular frequencies above approximately $5\times10^{14}$~rad.s$^{-1}$. In contrast, for $\varphi_{L} = 0.62$~eV, the rectification direction is negative at low angular frequencies, positive at intermediate frequencies, and negative again above approximately $2.6\times10^{14}$~rad.s$^{-1}$. For $\varphi_{L} \le 0.60$~eV, $B(\omega)$ is negative over the entire frequency range in Fig.~\ref{fig:5}(d). Thus, the lower barrier produces a nonmonotonic dependence of the rectification direction on the effective bias.

The physical origin of this nonmonotonic behavior is the change in the barrier deformation mechanism under forward and reverse effective biases. This is illustrated in Fig.~\ref{fig:5}(c) for $\varphi_{L} = 0.62$~eV under forward and reverse biases of 0.028, 0.12, and 0.2~V, which lie below, within, and above the bias range in which $B(\omega)$ is positive for this barrier. When the image force was included, increasing the forward bias mainly promoted Fowler--Nordheim tunneling by reducing the effective tunneling width, whereas increasing the reverse bias significantly lowered the overall barrier height because the relative electron energy changed more significantly with respect to the lower-workfunction side of the barrier. Consequently, the dominant factor determining the tunneling current changed with the effective bias: at some biases, the reduction in the tunneling width under forward bias dominated, whereas at other biases, the reduction in the barrier height under reverse bias dominated. Therefore, the rectification direction was determined by the balance between the reduction in the tunneling width under forward bias and the reduction in the barrier height under reverse bias. This balance resulted in a complicated bias dependence on the rectification direction (Fig.~\ref{fig:5}(d)). This balance also depends on the barrier height. For a higher barrier, the current is mainly carried by electrons with energies well below the barrier top, which are more sensitive to the tunneling width, and therefore the forward direction becomes dominant. For a lower barrier, a larger fraction of the current is carried by electrons near the barrier top, which are more sensitive to the barrier height, and the reverse direction becomes dominant.

The final sign of the short-circuit current was determined by combining this barrier-dependent rectification property with the gap-dependent field autocorrelation associated with near-field thermal radiation. Figures~\ref{fig:5}(e) and \ref{fig:5}(f) show $F(\omega)$ and the spectral contributions to the short-circuit current for the representative gap sizes, respectively. At each angular frequency, the sign of the spectral current was determined by the rectification direction at the corresponding effective bias, whereas its magnitude was determined by $F(\omega)$, that is, by the near-field absorption in the tunnel layer. The total short-circuit current was obtained by integrating the spectral contributions over the frequency range. Therefore, even for the same tunnel barrier, the integrated current could change sign depending on the vacuum gap because the near-field absorption spectrum varied strongly with the gap size. For a gap of 100~nm, the spectral components contributing to the positive current dominated, resulting in a positive integrated short-circuit current. By contrast, at a gap of 10~nm, the near-field absorption was strongly enhanced in the frequency range where the rectification direction was negative. Consequently, the negative spectral contribution surpassed the positive contribution, and the integrated short-circuit current became negative. For a gap of 1~\textmu m, the positive and negative contributions almost cancelled out, which corresponds to the second sign change at approximately 1~\textmu m in Fig.~\ref{fig:5}(b).

The results show that lowering the tunnel barrier height can enhance the tunneling probability; however, it also renders the rectification direction highly sensitive to the photon energy. The sign of the net PAT current is mainly determined by the barrier factor $B(\omega)$, which depends on the barrier height, whereas its magnitude is mainly determined by the field factor $F(\omega)$, which depends on the vacuum gap. This current reversal should be considered in energy conversion designs because it can reduce or reverse the extracted current. Conversely, a steep gap-dependent change in the current direction may be useful for gap sensing, where a sharp electrical response to nanoscale gap variations is desirable.

\subsection{Effect of the dielectric function of the tunneling layer}

In the previous section, we examined the influence of device design parameters on the PAT current generated from NFTR. Here, we focus on the dielectric response of the tunnel layer and clarify how it controls near-field absorption, the voltage component $V_{\omega}$ induced across the tunnel barrier, and the resulting PAT current.

The dielectric response of the tunnel layer has two distinct functions. First, it determines how efficiently the tunnel layer absorbs the electromagnetic energy transferred from the heat source. Second, it determines how effectively the radiation generates an electric field and hence $V_{\omega}$ across the tunnel barrier. However, these two effects do not necessarily vary in the same direction. Therefore, materials that absorb near-field radiation strongly may not always produce high PAT currents. This difference is first seen in the imaginary part of the dielectric function $\mathrm{Im}(\varepsilon_{\mathrm{ox}})$. A finite value is required for energy absorption in the tunnel layer, while it may not be key in the PAT current following Eq.~(\ref{eq:37}). It is also interesting to compare the associated quantities ($j_{\mathrm{sc}}$ and $P_{\omega}$) to the photon absorption density, $\int\frac{P_{\omega}}{\hbar\omega}\,d\omega$, which is the quantity of interest in the case of (thermo)photovoltaic diodes.

\begin{figure*}
\includegraphics[width=\textwidth]{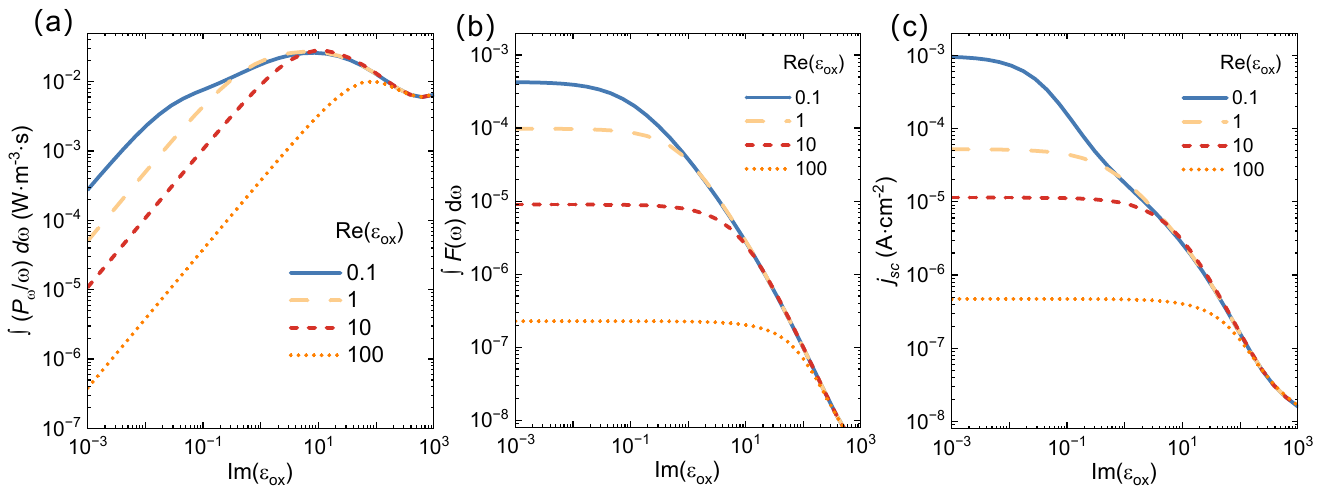}
\caption{Effect of the dielectric function of the tunnel layer on near-field photon absorption and photon-assisted tunneling (PAT) current. (a) Photon-density absorbed flux, $\int(P_{\omega}/\omega)\,d\omega$, calculated as a function of $\mathrm{Im}(\varepsilon_{\mathrm{ox}})$ for different $\mathrm{Re}(\varepsilon_{\mathrm{ox}})$ values. (b) Frequency-integrated field factor, $\int F(\omega)\,d\omega$ (Eq.~(\ref{eq:37})). (c) Corresponding short-circuit current density calculated using the PAT model. In these calculations, $\mathrm{Re}(\varepsilon_{\mathrm{ox}})$ and $\mathrm{Im}(\varepsilon_{\mathrm{ox}})$ of the tunnel layer are assumed to be constant in the relevant frequency range and are varied parametrically. The emitter is TiO$_{2}$, the top and bottom electrodes are Pt and Ti, respectively, the vacuum gap is 10~nm, and the tunnel-layer thickness is 3~nm.}
\label{fig:6}
\end{figure*}

In Fig.~\ref{fig:6}(a), it is shown that, in the low-loss regime, increasing $\mathrm{Im}(\varepsilon_{\mathrm{ox}})$ enhances the absorption of photons. It also enhances absorption of near-field electromagnetic energy (not shown). However, increasing $\mathrm{Im}(\varepsilon_{\mathrm{ox}})$ also increases dielectric damping. When $\mathrm{Im}(\varepsilon_{\mathrm{ox}})$ becomes comparable to $\mathrm{Re}(\varepsilon_{\mathrm{ox}})$, the additional loss no longer leads to a proportional increase in absorbed radiation. The dependence on $\mathrm{Re}(\varepsilon)$ indicates that the balance between absorption and damping is governed by both the real and imaginary parts of the dielectric function. This behavior can be understood in terms of the loss tangent, $\tan\delta = \mathrm{Im}(\varepsilon)/\mathrm{Re}(\varepsilon)$ \cite{Jonscher1981,Ramo1994}. When $\mathrm{Im}(\varepsilon_{\mathrm{ox}})$ is significantly lower than $\mathrm{Re}(\varepsilon_{\mathrm{ox}})$, dielectric loss provides the finite dissipation required for electromagnetic energy absorption. However, when $\mathrm{Im}(\varepsilon_{\mathrm{ox}})$ becomes comparable to $\mathrm{Re}(\varepsilon_{\mathrm{ox}})$, the loss tangent approaches unity. In this regime, the dissipative response is no longer a small perturbation relative to the energy-storage polarization response. Additional dielectric loss therefore damps the near-field electric field in the tunnel layer, so that $\int\frac{P_{\omega}}{\omega}\,d\omega$ saturates or reaches a maximum instead of increasing proportionally with $\mathrm{Im}(\varepsilon_{\mathrm{ox}})$, as observed in Fig.~\ref{fig:6}(a).

Despite the apparent relationship between the absorbed near-field radiation and current generation, the PAT current does not simply follow the trend in $\int\frac{P_{\omega}}{\omega}\,d\omega$. This is because PAT is driven by the voltage component $V_{\omega}$ induced across the tunnel layer, rather than by the absorbed heat flux itself. According to Eq.~(\ref{eq:35}), the squared electric-field amplitude in the tunnel layer is proportional to $\frac{P_{\omega}}{\omega}$ but inversely proportional to $\mathrm{Im}(\varepsilon_{\mathrm{ox}})$. Note that the spectral short-circuit current is proportional to $\frac{P_{\omega}}{\omega^{3}}$ and not directly $\frac{P_{\omega}}{\omega}$. The frequency integral of the field factor $F(\omega)$, which includes this dependence, is shown in Fig.~\ref{fig:6}(b). One can see in Figs.~\ref{fig:6}(b) and \ref{fig:6}(c) that neither $\int F(\omega)\,d\omega$ nor the short-circuit current depends on $\mathrm{Im}(\varepsilon_{\mathrm{ox}})$ when it is lower than $\mathrm{Re}(\varepsilon_{\mathrm{ox}})$. In this case the electric field is mostly driven by the interface conditions in the MIM, which depend on $\mathrm{Re}(\varepsilon_{\mathrm{ox}})$. When the imaginary part becomes larger, it plays a role on the boundary conditions at the interface and $j_{\mathrm{sc}}$ is impacted.

These results suggest that an epsilon-near-zero condition for the tunnel-layer material is favorable for enhancing $V_{\omega}$ and thereby increasing the PAT current.

\subsection{Effect of emitter material}

In this section, we examine how the emitter material impacts the fields in a TiO$_{2}$ tunnel layer, and thereby controls the generated PAT current.

A common idea in NFTR research is that matching the surface phonon-polariton resonances of the emitter and receiver should enhance electromagnetic coupling and maximize heat transfer. However, resonance matching is not necessarily optimal for PAT-based current generation as shown previously since $\langle V_{\omega}^{2}\rangle$ is not proportional to $\mathrm{Im}(\varepsilon_{\mathrm{ox}})$; hence, the absorption at frequencies where the tunnel layer has a high imaginary part is not necessarily optimal for current generation, even when the absorbed heat flux is high.

\begin{figure*}
\includegraphics[width=\textwidth]{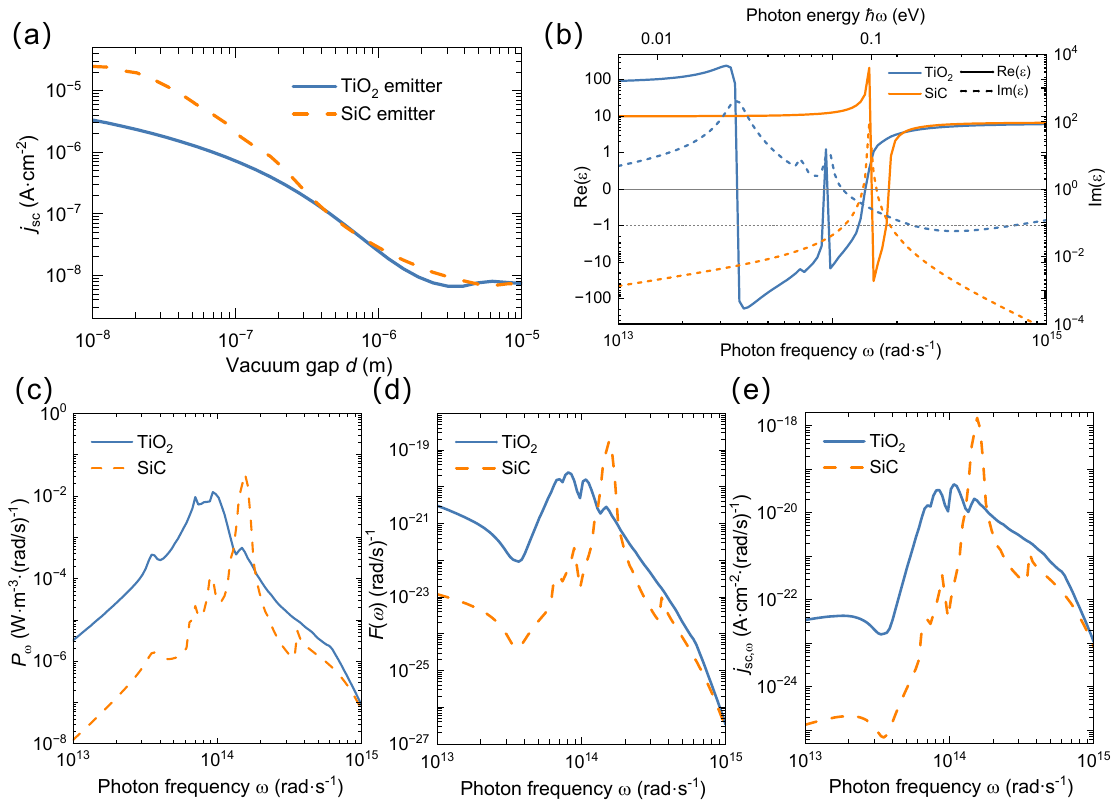}
\caption{Effect of emitter material on spectral heat-flux distribution and generated current in the Pt/TiO$_{2}$/Ti metal--insulator--metal (MIM) model. The heat source is either TiO$_{2}$ or SiC at 600~K, and the device temperature is fixed at 300~K. (a) Gap dependence of the generated short-circuit current. (b) Real (solid lines) and imaginary (dashed lines) parts of the dielectric functions of TiO$_{2}$ and SiC. (c) Spectral power absorbed in the TiO$_{2}$ tunnel layer, $P_{\omega}$, (d) field factor $F(\omega)$, and (e) spectral short-circuit current density $j_{\mathrm{sc},\omega}$ at a gap of 10~nm.}
\label{fig:7}
\end{figure*}

This was demonstrated by comparing TiO$_{2}$ and SiC heat sources while maintaining TiO$_{2}$ as the tunnel layer. As shown in Fig.~\ref{fig:7}(a), the SiC emitter produced a short-circuit current density approximately 7 times greater than that obtained with the TiO$_{2}$ emitter at a vacuum gap of 10~nm, and the difference decreased with increasing gap and became small above approximately 400~nm. This is counterintuitive from the viewpoint of material matching because the TiO$_{2}$-emitter/TiO$_{2}$-tunnel-layer combination is expected to provide stronger coupling between similar surface phonon modes. Figure~\ref{fig:7}(b) shows the dielectric functions of TiO$_{2}$ and SiC. The real part of the permittivity of SiC is negative between approximately $1.49\times10^{14}$ and $1.83\times10^{14}$~rad.s$^{-1}$ and becomes $-1$ at approximately $1.79\times10^{14}$~rad.s$^{-1}$, which corresponds to the surface phonon-polariton resonance at the SiC/vacuum interface. In this frequency range, the imaginary part of the permittivity of TiO$_{2}$ is low (approximately 0.2). Figure~\ref{fig:7}(c) shows the spectral power absorbed in the TiO$_{2}$ tunnel layer at a gap of 10~nm. The spectral distributions differ between the two emitters. The TiO$_{2}$ emitter produces several absorption peaks associated with the TiO$_{2}$ optical response, whereas the SiC emitter produces a concentrated peak at approximately $1.55\times10^{14}$~rad.s$^{-1}$, within the negative-permittivity band of SiC.

The spectral profiles shown in Figs.~\ref{fig:7}(c)--(e) explain why this difference increases the current. For the TiO$_{2}$ emitter, the heat flux is enhanced near frequencies where $\mathrm{Im}(\varepsilon)$ of the TiO$_{2}$ tunnel layer is high. Although this increases $P_{\omega}$, the high dielectric loss suppresses the electric-field amplitude, and $F(\omega)$, which is proportional to $\langle V_{\omega}^{2}\rangle$, is not strongly enhanced (Fig.~\ref{fig:7}(d)). For the SiC emitter, the dominant heat flux peak shifts away from the phonon loss peaks of the TiO$_{2}$ tunnel layer. As $\mathrm{Im}(\varepsilon)$ of TiO$_{2}$ is relatively low at this frequency, a significantly higher $F(\omega)$ is obtained for SiC. In addition, the barrier factor $B(\omega)$ of the Pt/TiO$_{2}$/Ti barrier is larger at this frequency than at the absorption peaks of the TiO$_{2}$ emitter, which further enhances the spectral short-circuit current density (Fig.~\ref{fig:7}(e)) and consequently the PAT current. Note that the frequency-integrated power absorbed in the tunnel layer is approximately 1.4 times larger for the SiC emitter than for the TiO$_{2}$ emitter, although it is smaller below approximately $1.3\times10^{14}$~rad.s$^{-1}$ (Fig.~\ref{fig:7}(c)).

These results demonstrate that the optimal emitter-tunnel-layer combination for near-field MIM rectennas cannot be determined solely by maximizing the total heat absorption or matching surface phonon resonances. Instead, the emitter should be selected to tailor the spectral position of the transferred heat flux, such that it overlaps with the frequency range in which the tunnel layer can sustain a high electric field with low dielectric damping and where the barrier factor $B(\omega)$ of the barrier is large. Spectral engineering of the near field is a central design principle for improving PAT-based current generation.

\section{Conclusions}

We theoretically investigated direct current generation from NFTR via PAT in a planar MIM tunnel diode. By combining fluctuational electrodynamics with a PAT-based current model, we showed that the thermal radiation absorbed in the tunnel layer can induce a voltage component across the tunnel barrier and generate a rectified current, even from moderate-temperature heat sources.

The generated current is controlled not only by the magnitude of the absorbed NFTR but also by the tunnel-barrier rectification property and the voltage component $V_{\omega}$ induced across the barrier. Reducing the vacuum gap enhances the current, whereas lowering the barrier height can increase the tunneling probability but may also reverse the net current direction when the spectral absorption shifts into the frequency range that favors reverse transport. The sign of the current is mainly determined by the barrier height, whereas the vacuum gap mainly changes its magnitude.

The central design principle is therefore to maximize the autocorrelation of the field due to the emitter rather than the absorbed heat flux. A low dielectric loss and a small real part of the tunnel-layer dielectric function are also favorable. The emitter material can further increase the current by shifting the dominant near-field absorption to the low-loss frequency range of the tunnel layer. These findings demonstrate a unique capability for generating current from low-temperature heat sources. This technology is highly promising for future applications similar to NFTR-based sensing and energy harvesting ones.

\begin{acknowledgments}
This work was supported by JSPS KAKENHI Grant Numbers JP24K00814, JP26K17772. This work was partly supported by The Iwatani Naoji Foundation. This study used facilities/equipment at the Smart System Super Integration Research Center (SIRC), Tohoku University. The authors thank J. Legendre.
\end{acknowledgments}

\appendix*
\makeatletter
\def\theequation@prefix{A}
\makeatother
\section{Stochastic tunnel current under illumination}

In addition to the static current (Eqs~(\ref{eq:24})--(\ref{eq:30})), a stochastic current is also generated in the oxide by the illumination \cite{Tucker1985}, which can be seen as a stochastic electric field. In the case of a monochromatic excitation, the AC current density generated is \cite{Tucker1985}
\begin{equation}
j_{\mathrm{illum,AC}} = \sum_{n=-\infty}^{\infty}
\frac{2n}{\alpha} J_{n}^{2}(\alpha)\,
j_{0}\!\left(V_{\mathrm{DC}}+\frac{n\hbar\omega}{e}\right) .
\label{eq:A1}
\end{equation}
For the small $\alpha = \frac{eV_{\omega}}{\hbar\omega}$ case, the AC current density is therefore
\begin{equation}
\begin{split}
j_{\mathrm{illum,AC}} &= \frac{\alpha}{2}\biggl[
j_{0}\!\left(V_{\mathrm{DC}}+\frac{\hbar\omega}{e}\right) \\
&\qquad - j_{0}\!\left(V_{\mathrm{DC}}-\frac{\hbar\omega}{e}\right)
\biggr] .
\end{split}
\label{eq:A2}
\end{equation}
For the sake of understanding, let us assume that $\frac{\hbar\omega}{e} \ll V_{\mathrm{DC}}$ as in section II C (condition not necessarily met in general). Then
\begin{subequations}
\begin{align}
j_{\mathrm{illum,AC}} &= V_{\omega}\cdot\frac{dj_{0}}{dV}(V_{\mathrm{DC}}) ,
\label{eq:A3a} \\
p_{\mathrm{illum,AC}} &= V_{\omega}^{2}\cdot\frac{dj_{0}}{dV}(V_{\mathrm{DC}}) .
\label{eq:A3b}
\end{align}
\end{subequations}
The average current is therefore zero. However, for a positive dynamic resistance $\frac{dV}{dj_{0}}$, some heat is dissipated under the $V_{\omega}$ excitation. This contribution does not depend on the second derivative. In case of negative differential resistance $\frac{dV}{dj_{0}} < 0$ it could arguably allow for some energy harvesting provided the high dynamics ($\omega\sim 10^{14}$~rad.s$^{-1}$) can be addressed (think of impedances, which are not discussed in this paper). For the general case of broadband excitation with an arbitrary value of $\frac{\hbar\omega}{eV_{\mathrm{DC}}}$, one gets
\begin{equation}
\begin{split}
p_{\mathrm{illum,AC}}
&= \int_{0}^{\infty}\frac{e}{2\hbar\omega} \langle V_{\omega}^{2}\rangle\cdot \\
&\quad \biggl[
j_{0}\!\left(V_{\mathrm{DC}}+\frac{\hbar\omega}{e}\right) \\
&\qquad - j_{0}\!\left(V_{\mathrm{DC}}-\frac{\hbar\omega}{e}\right)
\biggr] d\omega ,
\end{split}
\label{eq:A4}
\end{equation}
where $\langle V_{\omega}^{2}\rangle = \langle\left| E(\omega) \right|^{2}\rangle t_{\mathrm{ox}}^{2}$ as previously.

\bibliography{refs}

\begin{thebibliography}{45}%
\makeatletter
\providecommand \@ifxundefined [1]{%
 \@ifx{#1\undefined}
}%
\providecommand \@ifnum [1]{%
 \ifnum #1\expandafter \@firstoftwo
 \else \expandafter \@secondoftwo
 \fi
}%
\providecommand \@ifx [1]{%
 \ifx #1\expandafter \@firstoftwo
 \else \expandafter \@secondoftwo
 \fi
}%
\providecommand \natexlab [1]{#1}%
\providecommand \enquote  [1]{``#1''}%
\providecommand \bibnamefont  [1]{#1}%
\providecommand \bibfnamefont [1]{#1}%
\providecommand \citenamefont [1]{#1}%
\providecommand \href@noop [0]{\@secondoftwo}%
\providecommand \href [0]{\begingroup \@sanitize@url \@href}%
\providecommand \@href[1]{\@@startlink{#1}\@@href}%
\providecommand \@@href[1]{\endgroup#1\@@endlink}%
\providecommand \@sanitize@url [0]{\catcode `\\12\catcode `\$12\catcode
  `\&12\catcode `\#12\catcode `\^12\catcode `\_12\catcode `\%12\relax}%
\providecommand \@@startlink[1]{}%
\providecommand \@@endlink[0]{}%
\providecommand \url  [0]{\begingroup\@sanitize@url \@url }%
\providecommand \@url [1]{\endgroup\@href {#1}{\urlprefix }}%
\providecommand \urlprefix  [0]{URL }%
\providecommand \Eprint [0]{\href }%
\providecommand \doibase [0]{https://doi.org/}%
\providecommand \selectlanguage [0]{\@gobble}%
\providecommand \bibinfo  [0]{\@secondoftwo}%
\providecommand \bibfield  [0]{\@secondoftwo}%
\providecommand \translation [1]{[#1]}%
\providecommand \BibitemOpen [0]{}%
\providecommand \bibitemStop [0]{}%
\providecommand \bibitemNoStop [0]{.\EOS\space}%
\providecommand \EOS [0]{\spacefactor3000\relax}%
\providecommand \BibitemShut  [1]{\csname bibitem#1\endcsname}%
\let\auto@bib@innerbib\@empty
\bibitem [{\citenamefont {Rytov}\ \emph {et~al.}(1989)\citenamefont {Rytov},
  \citenamefont {Kravtsov},\ and\ \citenamefont {Tatarskii}}]{Rytov1989}%
  \BibitemOpen
  \bibfield  {author} {\bibinfo {author} {\bibfnamefont {S.~M.}\ \bibnamefont
  {Rytov}}, \bibinfo {author} {\bibfnamefont {Y.~A.}\ \bibnamefont
  {Kravtsov}},\ and\ \bibinfo {author} {\bibfnamefont {V.~I.}\ \bibnamefont
  {Tatarskii}},\ }\href@noop {} {\emph {\bibinfo {title} {Principles of
  Statistical Radiophysics}}}\ (\bibinfo  {publisher} {Springer},\ \bibinfo
  {address} {Berlin, Heidelberg},\ \bibinfo {year} {1989})\BibitemShut
  {NoStop}%
\bibitem [{\citenamefont {Polder}\ and\ \citenamefont
  {Van~Hove}(1971)}]{Polder1971}%
  \BibitemOpen
  \bibfield  {author} {\bibinfo {author} {\bibfnamefont {D.}~\bibnamefont
  {Polder}}\ and\ \bibinfo {author} {\bibfnamefont {M.}~\bibnamefont
  {Van~Hove}},\ }\bibfield  {title} {\bibinfo {title} {Theory of radiative heat
  transfer between closely spaced bodies},\ }\href@noop {} {\bibfield
  {journal} {\bibinfo  {journal} {Phys. Rev. B}\ }\textbf {\bibinfo {volume}
  {4}},\ \bibinfo {pages} {3303} (\bibinfo {year} {1971})}\BibitemShut
  {NoStop}%
\bibitem [{\citenamefont {Carminati}\ and\ \citenamefont
  {Greffet}(1999)}]{Carminati1999}%
  \BibitemOpen
  \bibfield  {author} {\bibinfo {author} {\bibfnamefont {R.}~\bibnamefont
  {Carminati}}\ and\ \bibinfo {author} {\bibfnamefont {J.-J.}\ \bibnamefont
  {Greffet}},\ }\bibfield  {title} {\bibinfo {title} {Near-field effects in
  spatial coherence of thermal sources},\ }\href@noop {} {\bibfield  {journal}
  {\bibinfo  {journal} {Phys. Rev. Lett.}\ }\textbf {\bibinfo {volume} {82}},\
  \bibinfo {pages} {1660} (\bibinfo {year} {1999})}\BibitemShut {NoStop}%
\bibitem [{\citenamefont {Narayanaswamy}\ \emph {et~al.}(2008)\citenamefont
  {Narayanaswamy}, \citenamefont {Shen},\ and\ \citenamefont
  {Chen}}]{Narayanaswamy2008}%
  \BibitemOpen
  \bibfield  {author} {\bibinfo {author} {\bibfnamefont {A.}~\bibnamefont
  {Narayanaswamy}}, \bibinfo {author} {\bibfnamefont {S.}~\bibnamefont
  {Shen}},\ and\ \bibinfo {author} {\bibfnamefont {G.}~\bibnamefont {Chen}},\
  }\bibfield  {title} {\bibinfo {title} {Near-field radiative heat transfer
  between a sphere and a substrate},\ }\href@noop {} {\bibfield  {journal}
  {\bibinfo  {journal} {Phys. Rev. B}\ }\textbf {\bibinfo {volume} {78}},\
  \bibinfo {pages} {115303} (\bibinfo {year} {2008})}\BibitemShut {NoStop}%
\bibitem [{\citenamefont {Rousseau}\ \emph {et~al.}(2009)\citenamefont
  {Rousseau}, \citenamefont {Siria}, \citenamefont {Jourdan}, \citenamefont
  {Volz}, \citenamefont {Comin}, \citenamefont {Chevrier},\ and\ \citenamefont
  {Greffet}}]{Rousseau2009}%
  \BibitemOpen
  \bibfield  {author} {\bibinfo {author} {\bibfnamefont {E.}~\bibnamefont
  {Rousseau}}, \bibinfo {author} {\bibfnamefont {A.}~\bibnamefont {Siria}},
  \bibinfo {author} {\bibfnamefont {G.}~\bibnamefont {Jourdan}}, \bibinfo
  {author} {\bibfnamefont {S.}~\bibnamefont {Volz}}, \bibinfo {author}
  {\bibfnamefont {F.}~\bibnamefont {Comin}}, \bibinfo {author} {\bibfnamefont
  {J.}~\bibnamefont {Chevrier}},\ and\ \bibinfo {author} {\bibfnamefont
  {J.-J.}\ \bibnamefont {Greffet}},\ }\bibfield  {title} {\bibinfo {title}
  {Radiative heat transfer at the nanoscale},\ }\href@noop {} {\bibfield
  {journal} {\bibinfo  {journal} {Nat. Photonics}\ }\textbf {\bibinfo {volume}
  {3}},\ \bibinfo {pages} {514} (\bibinfo {year} {2009})}\BibitemShut {NoStop}%
\bibitem [{\citenamefont {DeSutter}\ \emph {et~al.}(2019)\citenamefont
  {DeSutter}, \citenamefont {Tang},\ and\ \citenamefont
  {Francoeur}}]{DeSutter2019}%
  \BibitemOpen
  \bibfield  {author} {\bibinfo {author} {\bibfnamefont {J.}~\bibnamefont
  {DeSutter}}, \bibinfo {author} {\bibfnamefont {L.}~\bibnamefont {Tang}},\
  and\ \bibinfo {author} {\bibfnamefont {M.}~\bibnamefont {Francoeur}},\
  }\bibfield  {title} {\bibinfo {title} {A near-field radiative heat transfer
  device},\ }\href@noop {} {\bibfield  {journal} {\bibinfo  {journal} {Nat.
  Nanotechnol.}\ }\textbf {\bibinfo {volume} {14}},\ \bibinfo {pages} {751}
  (\bibinfo {year} {2019})}\BibitemShut {NoStop}%
\bibitem [{\citenamefont {DiMatteo}\ \emph {et~al.}(2001)\citenamefont
  {DiMatteo}, \citenamefont {Greiff}, \citenamefont {Finberg}, \citenamefont
  {Young-Waithe}, \citenamefont {Choy}, \citenamefont {Masaki},\ and\
  \citenamefont {Fonstad}}]{DiMatteo2001}%
  \BibitemOpen
  \bibfield  {author} {\bibinfo {author} {\bibfnamefont {R.~S.}\ \bibnamefont
  {DiMatteo}}, \bibinfo {author} {\bibfnamefont {P.}~\bibnamefont {Greiff}},
  \bibinfo {author} {\bibfnamefont {S.~L.}\ \bibnamefont {Finberg}}, \bibinfo
  {author} {\bibfnamefont {K.~A.}\ \bibnamefont {Young-Waithe}}, \bibinfo
  {author} {\bibfnamefont {H.~K.~H.}\ \bibnamefont {Choy}}, \bibinfo {author}
  {\bibfnamefont {M.~M.}\ \bibnamefont {Masaki}},\ and\ \bibinfo {author}
  {\bibfnamefont {C.~G.}\ \bibnamefont {Fonstad}},\ }\bibfield  {title}
  {\bibinfo {title} {Enhanced photogeneration of carriers in a semiconductor
  via coupling across a nonisothermal nanoscale vacuum gap},\ }\href@noop {}
  {\bibfield  {journal} {\bibinfo  {journal} {Appl. Phys. Lett.}\ }\textbf
  {\bibinfo {volume} {79}},\ \bibinfo {pages} {1894} (\bibinfo {year}
  {2001})}\BibitemShut {NoStop}%
\bibitem [{\citenamefont {Whale}\ and\ \citenamefont
  {Cravalho}(2002)}]{Whale2002}%
  \BibitemOpen
  \bibfield  {author} {\bibinfo {author} {\bibfnamefont {M.~D.}\ \bibnamefont
  {Whale}}\ and\ \bibinfo {author} {\bibfnamefont {E.~G.}\ \bibnamefont
  {Cravalho}},\ }\bibfield  {title} {\bibinfo {title} {Modeling and performance
  of microscale thermophotovoltaic energy conversion devices},\ }\href@noop {}
  {\bibfield  {journal} {\bibinfo  {journal} {IEEE Trans. Energy Convers.}\
  }\textbf {\bibinfo {volume} {17}},\ \bibinfo {pages} {130} (\bibinfo {year}
  {2002})}\BibitemShut {NoStop}%
\bibitem [{\citenamefont {Narayanaswamy}\ and\ \citenamefont
  {Chen}(2003)}]{Narayanaswamy2003}%
  \BibitemOpen
  \bibfield  {author} {\bibinfo {author} {\bibfnamefont {A.}~\bibnamefont
  {Narayanaswamy}}\ and\ \bibinfo {author} {\bibfnamefont {G.}~\bibnamefont
  {Chen}},\ }\bibfield  {title} {\bibinfo {title} {Surface modes for near field
  thermophotovoltaics},\ }\href@noop {} {\bibfield  {journal} {\bibinfo
  {journal} {Appl. Phys. Lett.}\ }\textbf {\bibinfo {volume} {82}},\ \bibinfo
  {pages} {3544} (\bibinfo {year} {2003})}\BibitemShut {NoStop}%
\bibitem [{\citenamefont {Laroche}\ \emph {et~al.}(2006)\citenamefont
  {Laroche}, \citenamefont {Carminati},\ and\ \citenamefont
  {Greffet}}]{Laroche2006}%
  \BibitemOpen
  \bibfield  {author} {\bibinfo {author} {\bibfnamefont {M.}~\bibnamefont
  {Laroche}}, \bibinfo {author} {\bibfnamefont {R.}~\bibnamefont {Carminati}},\
  and\ \bibinfo {author} {\bibfnamefont {J.-J.}\ \bibnamefont {Greffet}},\
  }\bibfield  {title} {\bibinfo {title} {Near-field thermophotovoltaic energy
  conversion},\ }\href@noop {} {\bibfield  {journal} {\bibinfo  {journal} {J.
  Appl. Phys.}\ }\textbf {\bibinfo {volume} {100}},\ \bibinfo {pages} {063704}
  (\bibinfo {year} {2006})}\BibitemShut {NoStop}%
\bibitem [{\citenamefont {Francoeur}\ \emph {et~al.}(2011)\citenamefont
  {Francoeur}, \citenamefont {Vaillon},\ and\ \citenamefont
  {Meng{\"{u}}{\c{c}}}}]{Francoeur2011}%
  \BibitemOpen
  \bibfield  {author} {\bibinfo {author} {\bibfnamefont {M.}~\bibnamefont
  {Francoeur}}, \bibinfo {author} {\bibfnamefont {R.}~\bibnamefont {Vaillon}},\
  and\ \bibinfo {author} {\bibfnamefont {M.~P.}\ \bibnamefont
  {Meng{\"{u}}{\c{c}}}},\ }\bibfield  {title} {\bibinfo {title} {Thermal
  impacts on the performance of nanoscale-gap thermophotovoltaic power
  generators},\ }\href@noop {} {\bibfield  {journal} {\bibinfo  {journal} {IEEE
  Trans. Energy Convers.}\ }\textbf {\bibinfo {volume} {26}},\ \bibinfo {pages}
  {686} (\bibinfo {year} {2011})}\BibitemShut {NoStop}%
\bibitem [{\citenamefont {Fiorino}\ \emph {et~al.}(2018)\citenamefont
  {Fiorino}, \citenamefont {Zhu}, \citenamefont {Thompson}, \citenamefont
  {Mittapally}, \citenamefont {Reddy},\ and\ \citenamefont
  {Meyhofer}}]{Fiorino2018}%
  \BibitemOpen
  \bibfield  {author} {\bibinfo {author} {\bibfnamefont {A.}~\bibnamefont
  {Fiorino}}, \bibinfo {author} {\bibfnamefont {L.}~\bibnamefont {Zhu}},
  \bibinfo {author} {\bibfnamefont {D.}~\bibnamefont {Thompson}}, \bibinfo
  {author} {\bibfnamefont {R.}~\bibnamefont {Mittapally}}, \bibinfo {author}
  {\bibfnamefont {P.}~\bibnamefont {Reddy}},\ and\ \bibinfo {author}
  {\bibfnamefont {E.}~\bibnamefont {Meyhofer}},\ }\bibfield  {title} {\bibinfo
  {title} {Nanogap near-field thermophotovoltaics},\ }\href@noop {} {\bibfield
  {journal} {\bibinfo  {journal} {Nat. Nanotechnol.}\ }\textbf {\bibinfo
  {volume} {13}},\ \bibinfo {pages} {806} (\bibinfo {year} {2018})}\BibitemShut
  {NoStop}%
\bibitem [{\citenamefont {Inoue}\ \emph {et~al.}(2019)\citenamefont {Inoue},
  \citenamefont {Koyama}, \citenamefont {Kang}, \citenamefont {Ikeda},
  \citenamefont {Asano},\ and\ \citenamefont {Noda}}]{Inoue2019}%
  \BibitemOpen
  \bibfield  {author} {\bibinfo {author} {\bibfnamefont {T.}~\bibnamefont
  {Inoue}}, \bibinfo {author} {\bibfnamefont {T.}~\bibnamefont {Koyama}},
  \bibinfo {author} {\bibfnamefont {D.~D.}\ \bibnamefont {Kang}}, \bibinfo
  {author} {\bibfnamefont {K.}~\bibnamefont {Ikeda}}, \bibinfo {author}
  {\bibfnamefont {T.}~\bibnamefont {Asano}},\ and\ \bibinfo {author}
  {\bibfnamefont {S.}~\bibnamefont {Noda}},\ }\bibfield  {title} {\bibinfo
  {title} {One-chip near-field thermophotovoltaic device integrating a
  thin-film thermal emitter and photovoltaic cell},\ }\href@noop {} {\bibfield
  {journal} {\bibinfo  {journal} {Nano Lett.}\ }\textbf {\bibinfo {volume}
  {19}},\ \bibinfo {pages} {3948} (\bibinfo {year} {2019})}\BibitemShut
  {NoStop}%
\bibitem [{\citenamefont {Lucchesi}\ \emph {et~al.}(2021)\citenamefont
  {Lucchesi}, \citenamefont {Cakiroglu}, \citenamefont {Perez}, \citenamefont
  {Taliercio}, \citenamefont {Tourni{\'{e}}}, \citenamefont {Chapuis},\ and\
  \citenamefont {Vaillon}}]{Lucchesi2021}%
  \BibitemOpen
  \bibfield  {author} {\bibinfo {author} {\bibfnamefont {C.}~\bibnamefont
  {Lucchesi}}, \bibinfo {author} {\bibfnamefont {D.}~\bibnamefont {Cakiroglu}},
  \bibinfo {author} {\bibfnamefont {J.~P.}\ \bibnamefont {Perez}}, \bibinfo
  {author} {\bibfnamefont {T.}~\bibnamefont {Taliercio}}, \bibinfo {author}
  {\bibfnamefont {E.}~\bibnamefont {Tourni{\'{e}}}}, \bibinfo {author}
  {\bibfnamefont {P.-O.}\ \bibnamefont {Chapuis}},\ and\ \bibinfo {author}
  {\bibfnamefont {R.}~\bibnamefont {Vaillon}},\ }\bibfield  {title} {\bibinfo
  {title} {Near-field thermophotovoltaic conversion with high electrical power
  density and cell efficiency above 14\%},\ }\href@noop {} {\bibfield
  {journal} {\bibinfo  {journal} {Nano Lett.}\ }\textbf {\bibinfo {volume}
  {21}},\ \bibinfo {pages} {4524} (\bibinfo {year} {2021})}\BibitemShut
  {NoStop}%
\bibitem [{\citenamefont {Tien}\ and\ \citenamefont {Gordon}(1963)}]{Tien1963}%
  \BibitemOpen
  \bibfield  {author} {\bibinfo {author} {\bibfnamefont {P.~K.}\ \bibnamefont
  {Tien}}\ and\ \bibinfo {author} {\bibfnamefont {J.~P.}\ \bibnamefont
  {Gordon}},\ }\bibfield  {title} {\bibinfo {title} {Multiphoton process
  observed in the interaction of microwave fields with the tunneling between
  superconductor films},\ }\href@noop {} {\bibfield  {journal} {\bibinfo
  {journal} {Phys. Rev.}\ }\textbf {\bibinfo {volume} {129}},\ \bibinfo {pages}
  {647} (\bibinfo {year} {1963})}\BibitemShut {NoStop}%
\bibitem [{\citenamefont {Cai}\ \emph {et~al.}(1990)\citenamefont {Cai},
  \citenamefont {Zheng}, \citenamefont {Hu}, \citenamefont {Lax}, \citenamefont
  {Shum},\ and\ \citenamefont {Alfano}}]{Cai1990}%
  \BibitemOpen
  \bibfield  {author} {\bibinfo {author} {\bibfnamefont {W.}~\bibnamefont
  {Cai}}, \bibinfo {author} {\bibfnamefont {T.~F.}\ \bibnamefont {Zheng}},
  \bibinfo {author} {\bibfnamefont {P.}~\bibnamefont {Hu}}, \bibinfo {author}
  {\bibfnamefont {M.}~\bibnamefont {Lax}}, \bibinfo {author} {\bibfnamefont
  {K.}~\bibnamefont {Shum}},\ and\ \bibinfo {author} {\bibfnamefont {R.~R.}\
  \bibnamefont {Alfano}},\ }\bibfield  {title} {\bibinfo {title}
  {Photon-assisted resonant tunneling through a double-barrier structure for
  infrared radiation detection},\ }\href@noop {} {\bibfield  {journal}
  {\bibinfo  {journal} {Phys. Rev. Lett.}\ }\textbf {\bibinfo {volume} {65}},\
  \bibinfo {pages} {104} (\bibinfo {year} {1990})}\BibitemShut {NoStop}%
\bibitem [{\citenamefont {Keay}\ \emph
  {et~al.}(1995{\natexlab{a}})\citenamefont {Keay}, \citenamefont {Zeuner},
  \citenamefont {Allen}, \citenamefont {Maranowski}, \citenamefont {Gossard},
  \citenamefont {Bhattacharya},\ and\ \citenamefont {Rodwell}}]{Keay1995a}%
  \BibitemOpen
  \bibfield  {author} {\bibinfo {author} {\bibfnamefont {B.~J.}\ \bibnamefont
  {Keay}}, \bibinfo {author} {\bibfnamefont {S.}~\bibnamefont {Zeuner}},
  \bibinfo {author} {\bibfnamefont {S.~J.}\ \bibnamefont {Allen}, \bibfnamefont
  {Jr.}}, \bibinfo {author} {\bibfnamefont {K.~D.}\ \bibnamefont {Maranowski}},
  \bibinfo {author} {\bibfnamefont {A.~C.}\ \bibnamefont {Gossard}}, \bibinfo
  {author} {\bibfnamefont {U.}~\bibnamefont {Bhattacharya}},\ and\ \bibinfo
  {author} {\bibfnamefont {M.~J.}\ \bibnamefont {Rodwell}},\ }\bibfield
  {title} {\bibinfo {title} {Dynamic localization, absolute negative
  conductance, and stimulated, multiphoton emission in sequential resonant
  tunneling semiconductor superlattices},\ }\href@noop {} {\bibfield  {journal}
  {\bibinfo  {journal} {Phys. Rev. Lett.}\ }\textbf {\bibinfo {volume} {75}},\
  \bibinfo {pages} {4102} (\bibinfo {year} {1995}{\natexlab{a}})}\BibitemShut
  {NoStop}%
\bibitem [{\citenamefont {Keay}\ \emph
  {et~al.}(1995{\natexlab{b}})\citenamefont {Keay}, \citenamefont {Allen},
  \citenamefont {Galan}, \citenamefont {Kaminski}, \citenamefont {Campman},
  \citenamefont {Gossard}, \citenamefont {Bhattacharya},\ and\ \citenamefont
  {Rodwell}}]{Keay1995b}%
  \BibitemOpen
  \bibfield  {author} {\bibinfo {author} {\bibfnamefont {B.~J.}\ \bibnamefont
  {Keay}}, \bibinfo {author} {\bibfnamefont {S.~J.}\ \bibnamefont {Allen},
  \bibfnamefont {Jr.}}, \bibinfo {author} {\bibfnamefont {J.}~\bibnamefont
  {Galan}}, \bibinfo {author} {\bibfnamefont {J.~P.}\ \bibnamefont {Kaminski}},
  \bibinfo {author} {\bibfnamefont {K.~L.}\ \bibnamefont {Campman}}, \bibinfo
  {author} {\bibfnamefont {A.~C.}\ \bibnamefont {Gossard}}, \bibinfo {author}
  {\bibfnamefont {U.}~\bibnamefont {Bhattacharya}},\ and\ \bibinfo {author}
  {\bibfnamefont {M.~J.}\ \bibnamefont {Rodwell}},\ }\bibfield  {title}
  {\bibinfo {title} {Photon-assisted electric field domains and
  multiphoton-assisted tunneling in semiconductor superlattices},\ }\href@noop
  {} {\bibfield  {journal} {\bibinfo  {journal} {Phys. Rev. Lett.}\ }\textbf
  {\bibinfo {volume} {75}},\ \bibinfo {pages} {4098} (\bibinfo {year}
  {1995}{\natexlab{b}})}\BibitemShut {NoStop}%
\bibitem [{\citenamefont {Unterrainer}\ \emph {et~al.}(1996)\citenamefont
  {Unterrainer}, \citenamefont {Keay}, \citenamefont {Wanke}, \citenamefont
  {Allen}, \citenamefont {Leonard}, \citenamefont {Medeiros-Ribeiro},
  \citenamefont {Bhattacharya},\ and\ \citenamefont
  {Rodwell}}]{Unterrainer1996}%
  \BibitemOpen
  \bibfield  {author} {\bibinfo {author} {\bibfnamefont {K.}~\bibnamefont
  {Unterrainer}}, \bibinfo {author} {\bibfnamefont {B.~J.}\ \bibnamefont
  {Keay}}, \bibinfo {author} {\bibfnamefont {M.~C.}\ \bibnamefont {Wanke}},
  \bibinfo {author} {\bibfnamefont {S.~J.}\ \bibnamefont {Allen}}, \bibinfo
  {author} {\bibfnamefont {D.}~\bibnamefont {Leonard}}, \bibinfo {author}
  {\bibfnamefont {G.}~\bibnamefont {Medeiros-Ribeiro}}, \bibinfo {author}
  {\bibfnamefont {U.}~\bibnamefont {Bhattacharya}},\ and\ \bibinfo {author}
  {\bibfnamefont {M.~J.~W.}\ \bibnamefont {Rodwell}},\ }\bibfield  {title}
  {\bibinfo {title} {Inverse {Bloch} oscillator: {Strong}
  terahertz-photocurrent resonances at the {Bloch} frequency},\ }\href@noop {}
  {\bibfield  {journal} {\bibinfo  {journal} {Phys. Rev. Lett.}\ }\textbf
  {\bibinfo {volume} {76}},\ \bibinfo {pages} {2973} (\bibinfo {year}
  {1996})}\BibitemShut {NoStop}%
\bibitem [{\citenamefont {Matarrese}\ and\ \citenamefont
  {Evenson}(1970)}]{Matarrese1970}%
  \BibitemOpen
  \bibfield  {author} {\bibinfo {author} {\bibfnamefont {L.~M.}\ \bibnamefont
  {Matarrese}}\ and\ \bibinfo {author} {\bibfnamefont {K.~M.}\ \bibnamefont
  {Evenson}},\ }\bibfield  {title} {\bibinfo {title} {Improved coupling to
  infrared whisker diodes by use of antenna theory},\ }\href@noop {} {\bibfield
   {journal} {\bibinfo  {journal} {Appl. Phys. Lett.}\ }\textbf {\bibinfo
  {volume} {17}},\ \bibinfo {pages} {8} (\bibinfo {year} {1970})}\BibitemShut
  {NoStop}%
\bibitem [{\citenamefont {Yasuoka}\ \emph {et~al.}(1978)\citenamefont
  {Yasuoka}, \citenamefont {Sakurada},\ and\ \citenamefont
  {Miyata}}]{Yasuoka1978}%
  \BibitemOpen
  \bibfield  {author} {\bibinfo {author} {\bibfnamefont {Y.}~\bibnamefont
  {Yasuoka}}, \bibinfo {author} {\bibfnamefont {T.}~\bibnamefont {Sakurada}},\
  and\ \bibinfo {author} {\bibfnamefont {T.-O.}\ \bibnamefont {Miyata}},\
  }\bibfield  {title} {\bibinfo {title} {Mechanism and properties of point
  contact {W--Ni} diode detectors at 10.6~\textmu m},\ }\href@noop {}
  {\bibfield  {journal} {\bibinfo  {journal} {Jpn. J. Appl. Phys.}\ }\textbf
  {\bibinfo {volume} {17}},\ \bibinfo {pages} {171} (\bibinfo {year}
  {1978})}\BibitemShut {NoStop}%
\bibitem [{\citenamefont {Small}\ \emph {et~al.}(1974)\citenamefont {Small},
  \citenamefont {Elchinger}, \citenamefont {Javan}, \citenamefont {Sanchez},
  \citenamefont {Bachner},\ and\ \citenamefont {Smythe}}]{Small1974}%
  \BibitemOpen
  \bibfield  {author} {\bibinfo {author} {\bibfnamefont {J.~G.}\ \bibnamefont
  {Small}}, \bibinfo {author} {\bibfnamefont {G.~M.}\ \bibnamefont
  {Elchinger}}, \bibinfo {author} {\bibfnamefont {A.}~\bibnamefont {Javan}},
  \bibinfo {author} {\bibfnamefont {A.}~\bibnamefont {Sanchez}}, \bibinfo
  {author} {\bibfnamefont {F.~J.}\ \bibnamefont {Bachner}},\ and\ \bibinfo
  {author} {\bibfnamefont {D.~L.}\ \bibnamefont {Smythe}},\ }\bibfield  {title}
  {\bibinfo {title} {Ac electron tunneling at infrared frequencies: {Thin-film}
  {M-O-M} diode structure with broad-band characteristics},\ }\href@noop {}
  {\bibfield  {journal} {\bibinfo  {journal} {Appl. Phys. Lett.}\ }\textbf
  {\bibinfo {volume} {24}},\ \bibinfo {pages} {275} (\bibinfo {year}
  {1974})}\BibitemShut {NoStop}%
\bibitem [{\citenamefont {Ward}\ \emph {et~al.}(2010)\citenamefont {Ward},
  \citenamefont {H{\"{u}}ser}, \citenamefont {Pauly}, \citenamefont {Cuevas},\
  and\ \citenamefont {Natelson}}]{Ward2010}%
  \BibitemOpen
  \bibfield  {author} {\bibinfo {author} {\bibfnamefont {D.~R.}\ \bibnamefont
  {Ward}}, \bibinfo {author} {\bibfnamefont {F.}~\bibnamefont {H{\"{u}}ser}},
  \bibinfo {author} {\bibfnamefont {F.}~\bibnamefont {Pauly}}, \bibinfo
  {author} {\bibfnamefont {J.~C.}\ \bibnamefont {Cuevas}},\ and\ \bibinfo
  {author} {\bibfnamefont {D.}~\bibnamefont {Natelson}},\ }\bibfield  {title}
  {\bibinfo {title} {Optical rectification and field enhancement in a plasmonic
  nanogap},\ }\href@noop {} {\bibfield  {journal} {\bibinfo  {journal} {Nat.
  Nanotechnol.}\ }\textbf {\bibinfo {volume} {5}},\ \bibinfo {pages} {732}
  (\bibinfo {year} {2010})}\BibitemShut {NoStop}%
\bibitem [{\citenamefont {Joshi}\ and\ \citenamefont
  {Moddel}(2016)}]{Joshi2016}%
  \BibitemOpen
  \bibfield  {author} {\bibinfo {author} {\bibfnamefont {S.}~\bibnamefont
  {Joshi}}\ and\ \bibinfo {author} {\bibfnamefont {G.}~\bibnamefont {Moddel}},\
  }\bibfield  {title} {\bibinfo {title} {Optical rectenna operation: {Where}
  {Maxwell} meets {Einstein}},\ }\href@noop {} {\bibfield  {journal} {\bibinfo
  {journal} {J. Phys. D: Appl. Phys.}\ }\textbf {\bibinfo {volume} {49}},\
  \bibinfo {pages} {265602} (\bibinfo {year} {2016})}\BibitemShut {NoStop}%
\bibitem [{\citenamefont {Sharma}\ \emph {et~al.}(2015)\citenamefont {Sharma},
  \citenamefont {Singh}, \citenamefont {Bougher},\ and\ \citenamefont
  {Cola}}]{Sharma2015}%
  \BibitemOpen
  \bibfield  {author} {\bibinfo {author} {\bibfnamefont {A.}~\bibnamefont
  {Sharma}}, \bibinfo {author} {\bibfnamefont {V.}~\bibnamefont {Singh}},
  \bibinfo {author} {\bibfnamefont {T.~L.}\ \bibnamefont {Bougher}},\ and\
  \bibinfo {author} {\bibfnamefont {B.~A.}\ \bibnamefont {Cola}},\ }\bibfield
  {title} {\bibinfo {title} {A carbon nanotube optical rectenna},\ }\href@noop
  {} {\bibfield  {journal} {\bibinfo  {journal} {Nat. Nanotechnol.}\ }\textbf
  {\bibinfo {volume} {10}},\ \bibinfo {pages} {1027} (\bibinfo {year}
  {2015})}\BibitemShut {NoStop}%
\bibitem [{\citenamefont {Davids}\ \emph {et~al.}(2020)\citenamefont {Davids},
  \citenamefont {Kirsch}, \citenamefont {Starbuck}, \citenamefont {Jarecki},
  \citenamefont {Shank},\ and\ \citenamefont {Peters}}]{Davids2020}%
  \BibitemOpen
  \bibfield  {author} {\bibinfo {author} {\bibfnamefont {P.~S.}\ \bibnamefont
  {Davids}}, \bibinfo {author} {\bibfnamefont {J.}~\bibnamefont {Kirsch}},
  \bibinfo {author} {\bibfnamefont {A.}~\bibnamefont {Starbuck}}, \bibinfo
  {author} {\bibfnamefont {R.}~\bibnamefont {Jarecki}}, \bibinfo {author}
  {\bibfnamefont {J.}~\bibnamefont {Shank}},\ and\ \bibinfo {author}
  {\bibfnamefont {D.}~\bibnamefont {Peters}},\ }\bibfield  {title} {\bibinfo
  {title} {Electrical power generation from moderate-temperature radiative
  thermal sources},\ }\href@noop {} {\bibfield  {journal} {\bibinfo  {journal}
  {Science}\ }\textbf {\bibinfo {volume} {367}},\ \bibinfo {pages} {1341}
  (\bibinfo {year} {2020})}\BibitemShut {NoStop}%
\bibitem [{\citenamefont {Matsuura}\ \emph {et~al.}(2022)\citenamefont
  {Matsuura}, \citenamefont {Shimizu}, \citenamefont {Liu},\ and\ \citenamefont
  {Yugami}}]{Matsuura2022}%
  \BibitemOpen
  \bibfield  {author} {\bibinfo {author} {\bibfnamefont {D.}~\bibnamefont
  {Matsuura}}, \bibinfo {author} {\bibfnamefont {M.}~\bibnamefont {Shimizu}},
  \bibinfo {author} {\bibfnamefont {Z.}~\bibnamefont {Liu}},\ and\ \bibinfo
  {author} {\bibfnamefont {H.}~\bibnamefont {Yugami}},\ }\bibfield  {title}
  {\bibinfo {title} {Optical rectenna with wide wavelength coverage from a
  hollow resonator coupled with a metal--insulator--metal tunnel diode},\
  }\href@noop {} {\bibfield  {journal} {\bibinfo  {journal} {Appl. Phys.
  Express}\ }\textbf {\bibinfo {volume} {15}},\ \bibinfo {pages} {062001}
  (\bibinfo {year} {2022})}\BibitemShut {NoStop}%
\bibitem [{\citenamefont {Rytov}(1959)}]{Rytov1959}%
  \BibitemOpen
  \bibfield  {author} {\bibinfo {author} {\bibfnamefont {S.~M.}\ \bibnamefont
  {Rytov}},\ }\href@noop {} {\emph {\bibinfo {title} {Theory of electric
  fluctuations and thermal radiation}}},\ \bibinfo {type} {Report No.}\
  \bibinfo {number} {AFCRC-TR-59-162}\ (\bibinfo {year} {1959})\BibitemShut
  {NoStop}%
\bibitem [{\citenamefont {Francoeur}\ \emph {et~al.}(2009)\citenamefont
  {Francoeur}, \citenamefont {Meng{\"{u}}{\c{c}}},\ and\ \citenamefont
  {Vaillon}}]{Francoeur2009}%
  \BibitemOpen
  \bibfield  {author} {\bibinfo {author} {\bibfnamefont {M.}~\bibnamefont
  {Francoeur}}, \bibinfo {author} {\bibfnamefont {M.~P.}\ \bibnamefont
  {Meng{\"{u}}{\c{c}}}},\ and\ \bibinfo {author} {\bibfnamefont
  {R.}~\bibnamefont {Vaillon}},\ }\bibfield  {title} {\bibinfo {title}
  {Solution of near-field thermal radiation in one-dimensional layered media
  using dyadic {Green}'s functions and the scattering matrix method},\
  }\href@noop {} {\bibfield  {journal} {\bibinfo  {journal} {J. Quant.
  Spectrosc. Radiat. Transfer}\ }\textbf {\bibinfo {volume} {110}},\ \bibinfo
  {pages} {2002} (\bibinfo {year} {2009})}\BibitemShut {NoStop}%
\bibitem [{\citenamefont {Legendre}(2023)}]{Legendre2023}%
  \BibitemOpen
  \bibfield  {author} {\bibinfo {author} {\bibfnamefont {J.}~\bibnamefont
  {Legendre}},\ }\emph {\bibinfo {title} {Theoretical and numerical analysis of
  near-field thermophotonic energy harvesters}},\ \href@noop {} {Ph.D.
  thesis},\ \bibinfo  {school} {INSA Lyon} (\bibinfo {year} {2023})\BibitemShut
  {NoStop}%
\bibitem [{\citenamefont {Tucker}(1979)}]{Tucker1979}%
  \BibitemOpen
  \bibfield  {author} {\bibinfo {author} {\bibfnamefont {J.~R.}\ \bibnamefont
  {Tucker}},\ }\bibfield  {title} {\bibinfo {title} {Quantum limited detection
  in tunnel junction mixers},\ }\href@noop {} {\bibfield  {journal} {\bibinfo
  {journal} {IEEE J. Quantum Electron.}\ }\textbf {\bibinfo {volume} {15}},\
  \bibinfo {pages} {1234} (\bibinfo {year} {1979})}\BibitemShut {NoStop}%
\bibitem [{\citenamefont {Eliasson}(2001)}]{Eliasson2001}%
  \BibitemOpen
  \bibfield  {author} {\bibinfo {author} {\bibfnamefont {B.~J.}\ \bibnamefont
  {Eliasson}},\ }\emph {\bibinfo {title} {Metal-insulator-metal diodes for
  solar energy conversion}},\ \href@noop {} {Ph.D. thesis},\ \bibinfo  {school}
  {University of Colorado Boulder} (\bibinfo {year} {2001})\BibitemShut
  {NoStop}%
\bibitem [{\citenamefont {Grover}(2011)}]{Grover2011}%
  \BibitemOpen
  \bibfield  {author} {\bibinfo {author} {\bibfnamefont {S.}~\bibnamefont
  {Grover}},\ }\emph {\bibinfo {title} {Diodes for optical rectennas}},\
  \href@noop {} {Ph.D. thesis},\ \bibinfo  {school} {University of Colorado
  Boulder} (\bibinfo {year} {2011})\BibitemShut {NoStop}%
\bibitem [{\citenamefont {W{\"{u}}rfel}(1982)}]{Wurfel1982}%
  \BibitemOpen
  \bibfield  {author} {\bibinfo {author} {\bibfnamefont {P.}~\bibnamefont
  {W{\"{u}}rfel}},\ }\bibfield  {title} {\bibinfo {title} {The chemical
  potential of radiation},\ }\href@noop {} {\bibfield  {journal} {\bibinfo
  {journal} {J. Phys. C: Solid State Phys.}\ }\textbf {\bibinfo {volume}
  {15}},\ \bibinfo {pages} {3967} (\bibinfo {year} {1982})}\BibitemShut
  {NoStop}%
\bibitem [{\citenamefont {Ando}\ and\ \citenamefont {Itoh}(1987)}]{Ando1987}%
  \BibitemOpen
  \bibfield  {author} {\bibinfo {author} {\bibfnamefont {Y.}~\bibnamefont
  {Ando}}\ and\ \bibinfo {author} {\bibfnamefont {T.}~\bibnamefont {Itoh}},\
  }\bibfield  {title} {\bibinfo {title} {Calculation of transmission tunneling
  current across arbitrary potential barriers},\ }\href@noop {} {\bibfield
  {journal} {\bibinfo  {journal} {J. Appl. Phys.}\ }\textbf {\bibinfo {volume}
  {61}},\ \bibinfo {pages} {1497} (\bibinfo {year} {1987})}\BibitemShut
  {NoStop}%
\bibitem [{\citenamefont {Hashem}\ \emph {et~al.}(2013)\citenamefont {Hashem},
  \citenamefont {Rafat},\ and\ \citenamefont {Soliman}}]{Hashem2013}%
  \BibitemOpen
  \bibfield  {author} {\bibinfo {author} {\bibfnamefont {I.~E.}\ \bibnamefont
  {Hashem}}, \bibinfo {author} {\bibfnamefont {N.~H.}\ \bibnamefont {Rafat}},\
  and\ \bibinfo {author} {\bibfnamefont {E.~A.}\ \bibnamefont {Soliman}},\
  }\bibfield  {title} {\bibinfo {title} {Theoretical study of
  metal-insulator-metal tunneling diode figures of merit},\ }\href@noop {}
  {\bibfield  {journal} {\bibinfo  {journal} {IEEE J. Quantum Electron.}\
  }\textbf {\bibinfo {volume} {49}},\ \bibinfo {pages} {72} (\bibinfo {year}
  {2013})}\BibitemShut {NoStop}%
\bibitem [{\citenamefont {Simmons}(1963)}]{Simmons1963}%
  \BibitemOpen
  \bibfield  {author} {\bibinfo {author} {\bibfnamefont {J.~G.}\ \bibnamefont
  {Simmons}},\ }\bibfield  {title} {\bibinfo {title} {Generalized formula for
  the electric tunnel effect between similar electrodes separated by a thin
  insulating film},\ }\href@noop {} {\bibfield  {journal} {\bibinfo  {journal}
  {J. Appl. Phys.}\ }\textbf {\bibinfo {volume} {34}},\ \bibinfo {pages} {1793}
  (\bibinfo {year} {1963})}\BibitemShut {NoStop}%
\bibitem [{\citenamefont {Davids}\ and\ \citenamefont
  {Shank}(2018)}]{Davids2018}%
  \BibitemOpen
  \bibfield  {author} {\bibinfo {author} {\bibfnamefont {P.~S.}\ \bibnamefont
  {Davids}}\ and\ \bibinfo {author} {\bibfnamefont {J.}~\bibnamefont {Shank}},\
  }\bibfield  {title} {\bibinfo {title} {Density matrix approach to
  photon-assisted tunneling in the transfer {Hamiltonian} formalism},\
  }\href@noop {} {\bibfield  {journal} {\bibinfo  {journal} {Phys. Rev. B}\
  }\textbf {\bibinfo {volume} {97}},\ \bibinfo {pages} {075411} (\bibinfo
  {year} {2018})}\BibitemShut {NoStop}%
\bibitem [{\citenamefont {Shank}\ \emph {et~al.}(2018)\citenamefont {Shank},
  \citenamefont {Kadlec}, \citenamefont {Jarecki}, \citenamefont {Starbuck},
  \citenamefont {Howell}, \citenamefont {Peters},\ and\ \citenamefont
  {Davids}}]{Shank2018}%
  \BibitemOpen
  \bibfield  {author} {\bibinfo {author} {\bibfnamefont {J.}~\bibnamefont
  {Shank}}, \bibinfo {author} {\bibfnamefont {E.~A.}\ \bibnamefont {Kadlec}},
  \bibinfo {author} {\bibfnamefont {R.~L.}\ \bibnamefont {Jarecki}}, \bibinfo
  {author} {\bibfnamefont {A.}~\bibnamefont {Starbuck}}, \bibinfo {author}
  {\bibfnamefont {S.}~\bibnamefont {Howell}}, \bibinfo {author} {\bibfnamefont
  {D.~W.}\ \bibnamefont {Peters}},\ and\ \bibinfo {author} {\bibfnamefont
  {P.~S.}\ \bibnamefont {Davids}},\ }\bibfield  {title} {\bibinfo {title}
  {Power generation from a radiative thermal source using a large-area infrared
  rectenna},\ }\href@noop {} {\bibfield  {journal} {\bibinfo  {journal} {Phys.
  Rev. Appl.}\ }\textbf {\bibinfo {volume} {9}},\ \bibinfo {pages} {054040}
  (\bibinfo {year} {2018})}\BibitemShut {NoStop}%
\bibitem [{\citenamefont {Joshi}\ and\ \citenamefont
  {Moddel}(2013)}]{Joshi2013}%
  \BibitemOpen
  \bibfield  {author} {\bibinfo {author} {\bibfnamefont {S.}~\bibnamefont
  {Joshi}}\ and\ \bibinfo {author} {\bibfnamefont {G.}~\bibnamefont {Moddel}},\
  }\bibfield  {title} {\bibinfo {title} {Efficiency limits of rectenna solar
  cells: {Theory} of broadband photon-assisted tunneling},\ }\href@noop {}
  {\bibfield  {journal} {\bibinfo  {journal} {Appl. Phys. Lett.}\ }\textbf
  {\bibinfo {volume} {102}},\ \bibinfo {pages} {083901} (\bibinfo {year}
  {2013})}\BibitemShut {NoStop}%
\bibitem [{\citenamefont {Matsuura}\ \emph {et~al.}(2019)\citenamefont
  {Matsuura}, \citenamefont {Shimizu},\ and\ \citenamefont
  {Yugami}}]{Matsuura2019}%
  \BibitemOpen
  \bibfield  {author} {\bibinfo {author} {\bibfnamefont {D.}~\bibnamefont
  {Matsuura}}, \bibinfo {author} {\bibfnamefont {M.}~\bibnamefont {Shimizu}},\
  and\ \bibinfo {author} {\bibfnamefont {H.}~\bibnamefont {Yugami}},\
  }\bibfield  {title} {\bibinfo {title} {High-current density and
  high-asymmetry {MIIM} diode based on oxygen-non-stoichiometry controlled
  homointerface structure for optical rectenna},\ }\href@noop {} {\bibfield
  {journal} {\bibinfo  {journal} {Sci. Rep.}\ }\textbf {\bibinfo {volume}
  {9}},\ \bibinfo {pages} {19639} (\bibinfo {year} {2019})}\BibitemShut
  {NoStop}%
\bibitem [{\citenamefont {Liu}\ \emph {et~al.}(2023)\citenamefont {Liu},
  \citenamefont {Abe}, \citenamefont {Shimizu},\ and\ \citenamefont
  {Yugami}}]{Liu2023}%
  \BibitemOpen
  \bibfield  {author} {\bibinfo {author} {\bibfnamefont {Z.}~\bibnamefont
  {Liu}}, \bibinfo {author} {\bibfnamefont {S.}~\bibnamefont {Abe}}, \bibinfo
  {author} {\bibfnamefont {M.}~\bibnamefont {Shimizu}},\ and\ \bibinfo {author}
  {\bibfnamefont {H.}~\bibnamefont {Yugami}},\ }\bibfield  {title} {\bibinfo
  {title} {Enhanced current density and asymmetry of metal--insulator--metal
  diodes based on self-assembly of {Pt} nanoparticles for optical rectennas},\
  }\href@noop {} {\bibfield  {journal} {\bibinfo  {journal} {Appl. Phys.
  Lett.}\ }\textbf {\bibinfo {volume} {122}},\ \bibinfo {pages} {093502}
  (\bibinfo {year} {2023})}\BibitemShut {NoStop}%
\bibitem [{\citenamefont {Jonscher}(1981)}]{Jonscher1981}%
  \BibitemOpen
  \bibfield  {author} {\bibinfo {author} {\bibfnamefont {A.~K.}\ \bibnamefont
  {Jonscher}},\ }\bibfield  {title} {\bibinfo {title} {A new understanding of
  the dielectric relaxation of solids},\ }\href@noop {} {\bibfield  {journal}
  {\bibinfo  {journal} {J. Mater. Sci.}\ }\textbf {\bibinfo {volume} {16}},\
  \bibinfo {pages} {2037} (\bibinfo {year} {1981})}\BibitemShut {NoStop}%
\bibitem [{\citenamefont {Ramo}\ \emph {et~al.}(1994)\citenamefont {Ramo},
  \citenamefont {Whinnery},\ and\ \citenamefont {Van~Duzer}}]{Ramo1994}%
  \BibitemOpen
  \bibfield  {author} {\bibinfo {author} {\bibfnamefont {S.}~\bibnamefont
  {Ramo}}, \bibinfo {author} {\bibfnamefont {J.~R.}\ \bibnamefont {Whinnery}},\
  and\ \bibinfo {author} {\bibfnamefont {T.}~\bibnamefont {Van~Duzer}},\
  }\href@noop {} {\emph {\bibinfo {title} {Fields and Waves in Communication
  Electronics}}},\ \bibinfo {edition} {3rd}\ ed.\ (\bibinfo  {publisher} {John
  Wiley \& Sons},\ \bibinfo {address} {New York},\ \bibinfo {year}
  {1994})\BibitemShut {NoStop}%
\bibitem [{\citenamefont {Tucker}\ and\ \citenamefont
  {Feldman}(1985)}]{Tucker1985}%
  \BibitemOpen
  \bibfield  {author} {\bibinfo {author} {\bibfnamefont {J.~R.}\ \bibnamefont
  {Tucker}}\ and\ \bibinfo {author} {\bibfnamefont {M.~J.}\ \bibnamefont
  {Feldman}},\ }\bibfield  {title} {\bibinfo {title} {Quantum detection at
  millimeter wavelengths},\ }\href@noop {} {\bibfield  {journal} {\bibinfo
  {journal} {Rev. Mod. Phys.}\ }\textbf {\bibinfo {volume} {57}},\ \bibinfo
  {pages} {1055} (\bibinfo {year} {1985})}\BibitemShut {NoStop}%
\end{thebibliography}%

\end{document}